\PassOptionsToPackage{nameinlink}{cleveref}
\documentclass[a4paper,USenglish,oldauthorstyle,cleveref,autoref,numberwithinsect]{lipics-v2021}
\hideLIPIcs
\usepackage{mathtools}
\usepackage{booktabs,tabularx,array}
\usepackage{microtype}
\usepackage{tikz}
\usepackage{float}
\usepackage{needspace}
\definecolor{leanPink}{HTML}{D43D79}
\newcommand{\leanIcon}{%
  \tikz[baseline=-.055em,x=1em,y=1em,line width=.055em,
        draw=leanPink,line cap=round,line join=round]{%
    \draw (0,.72) -- (.31,.54) -- (.31,.18) -- (0,0)
          -- (-.31,.18) -- (-.31,.54) -- cycle;
    \draw (-.31,.54) -- (0,.36) -- (.31,.54) (0,.36) -- (0,0);}}
\allowdisplaybreaks[2]
\newcommand{\R}{\mathbb R}
\newcommand{\C}{\mathbb C}
\newcommand{\Q}{\mathbb Q}

\newcommand{\Holant}{\operatorname{Holant}}
\newcommand{\Holantstar}{\operatorname{Holant}^{*}}
\newcommand{\FP}{\mathsf{FP}}
\newcommand{\shP}{\#\mathsf P}
\newcommand{\Sym}{\operatorname{Sym}}
\newcommand{\End}{\operatorname{End}}
\newcommand{\im}{\operatorname{im}}
\newcommand{\rank}{\operatorname{rank}}
\newcommand{\tr}{\operatorname{tr}}
\newcommand{\GL}{\operatorname{GL}}
\newcommand{\Lie}{\operatorname{Lie}}
\newcommand{\gl}{\mathfrak{gl}}
\newcommand{\slie}{\mathfrak{sl}}
\newcommand{\spie}{\mathfrak{sp}}
\newcommand{\csp}{\mathfrak{csp}}
\newcommand{\diag}{\operatorname{diag}}
\newcommand{\Rea}{\operatorname{Re}}
\newcommand{\ExactOne}{\operatorname{ExactOne}_3}

\newcommand{\ip}[2]{\langle #1,#2\rangle}
\newcommand{\norm}[1]{\lVert #1\rVert}
\newcommand{\ot}{\otimes}
\DeclareMathOperator{\spanop}{span}
\title{A Holant\texorpdfstring{$^{*}$}{*} Dichotomy for a Single Real Symmetric Ternary Signature on Arbitrary Finite Domains}
\titlerunning{A Holant\texorpdfstring{$^{*}$}{*} Dichotomy on Arbitrary Finite Domains}
\author{Chenghua Liu}{Institute of Software, Chinese Academy of Sciences, Beijing, China}{liuch.russell@gmail.com}{}{}
\author{Boning Meng}{University of Regensburg, Regensburg, Germany}{mengboning2013@gmail.com}{}{}
\authorrunning{C. Liu and B. Meng}
\Copyright{Chenghua Liu and Boning Meng}
\EventShortTitle{}
\AtBeginDocument{\hypersetup{pdfauthor={Chenghua Liu and Boning Meng},pdfsubject={Exact counting on arbitrary finite domains}}}
\begin{document}
\nolinenumbers
\maketitle
\begin{abstract}
We prove a complexity dichotomy for \(\Holantstar(f)\), where \(f\) is a single real algebraic symmetric ternary signature on an arbitrary finite domain and all unary signatures are available. The problem is in \(\FP\) if a real orthogonal holographic transformation decomposes \(f\) into a direct sum of one-dimensional line blocks, two-dimensional harmonic blocks, and a possible zero block. Otherwise, the problem is \(\shP\)-hard under polynomial-time Turing reductions even with a fixed finite set of complex algebraic unaries. The criterion is decidable. Outside these tractable cases, we use matrices to describe how signatures combine and to identify combinations that encode a hard counting problem.
\end{abstract}

\section{Introduction}\label{sec:intro}
A Holant problem evaluates a network of local functions, called signatures, whose variables are the edges of a graph. Each edge variable occurs at its two endpoints. For example, if each vertex requires exactly one incident edge to be selected, the network counts perfect matchings. The same framework describes edge colorings and tensor-network contractions.

Equality signatures of arbitrary arity let us identify any number of variables and thus express counting constraint satisfaction problems (\(\#\mathrm{CSP}\)). For complex algebraic weights on arbitrary finite domains, Cai and Chen proved a \(\#\mathrm{CSP}\) dichotomy~\cite{CC17}. Liu and Meng proved that its tractability criterion is decidable and that Block Orthogonality implies the other two conditions~\cite{LM26Block}. In a Holant problem, the available signatures may give us no way to identify three or more variables. The restriction to two occurrences also permits additional algorithms based on holographic transformations~\cite{Val08,CLX11}.

For a signature set \(\mathcal F\), the problem \(\Holantstar(\mathcal F)\) allows all unary signatures for free. We write \(\Holantstar(f)\) when \(\mathcal F=\{f\}\). We study a single ternary \(f\) that is symmetric in its three inputs. Every degree-three vertex carries \(f\), and each leaf can carry a different unary signature. How does the complexity of evaluating such a network depend on \(f\) as the domain size grows?

\paragraph*{From Boolean to larger domains.}
On the Boolean domain, dichotomies are known for several choices of free signatures~\cite{CLX11,CLX20,CHL12,Back17,CLX18,Back21} and restrictions on the weights~\cite{HL16,LW18,CFS20,SC20}. Other lines of work study vanishing signatures and arity restrictions~\cite{CGW16V,YHF24,MWXZ25}, vertex models~\cite{CFX18,CF23}, and Eulerian orientations~\cite{CFS20EO,MWX25,GSS26}. Liu and Meng used the growth of binary transfer groups to classify complex Boolean Holant with binary disequality~\cite{LM26Disequality}. Liu, Meng, and Wang established the full dichotomy for arbitrary finite sets of complex algebraic Boolean signatures~\cite{LMW26Holant}.

On larger domains, the dimension of the space on which a binary signature acts becomes a parameter of the classification. \Cref{tab:comparison} summarizes the scope of selected results.

\begin{table}[H]
\centering
\caption{Selected higher-domain dichotomies. Here \(f\) is a single symmetric ternary signature and \(\mathcal F\) denotes a family of symmetric signatures of arbitrary arities. The star indicates that unary signatures are freely available.}\label{tab:comparison}
\begin{tabularx}{\textwidth}{@{}>{\raggedright\arraybackslash}p{.248\textwidth}>{\raggedright\arraybackslash}p{.135\textwidth}>{\raggedright\arraybackslash}X@{}}
\toprule
Reference & Domain & Problem and signatures\\
\midrule
Cai--Lu--Xia \cite{CLX13,CLX26}&\(3\)&\(\Holantstar(f)\), complex-valued\\
Cai--Guo--Williams \cite{CGW16}&Any fixed \(q\)&\(\Holant(f)\), complex-valued, domain-permutation invariant\\
Liu--Fan--Cai \cite{LFC25}&\(4\)&\(\Holantstar(f)\), \(\{0,1\}\)-valued\\
Cai--Ihm \cite{CI25}&\(3\)&\(\Holantstar(\mathcal F)\), real-valued\\
Cai--Ihm \cite{CI26}&\(3\)&\(\Holantstar(\mathcal F)\), complex-valued\\
Li \cite{Li26Four}&\(4\)&\(\Holantstar(f)\), real algebraic\\
Li \cite{Li26All}&Any fixed \(q\)&\(\Holantstar(\mathcal F)\), real-valued\\
\midrule
This paper&Any fixed \(q\)&\(\Holantstar(f)\), real algebraic, complex algebraic unaries\\
\bottomrule
\end{tabularx}
\end{table}

\paragraph*{Comparison with previous work.}
Cai, Lu, and Xia use holographic reductions to classify a single complex-valued ternary signature on domain three~\cite{CLX13,CLX26}. Liu, Fan, and Cai use gadgets and interpolation to restrict a four-element domain to three elements, where they can apply the earlier dichotomy~\cite{LFC25}. On domain three, Cai and Ihm treat families of arbitrary arities. Their real-valued classification exploits the geometry of tensor decompositions~\cite{CI25}, and their complex-valued classification uses group actions and the spin representation of \(\mathrm{SL}_2(\C)\)~\cite{CI26}.

Cai, Guo, and Williams allow arbitrary domain size and complex weights without free unaries~\cite{CGW16}. They assume that simultaneously relabeling the domain elements leaves the signature unchanged. Together with symmetry in the arguments, this leaves at most three values, according to whether an input triple has one, two, or three distinct labels. Their analysis uses algebraic curves, Siegel's theorem, and Galois theory.

We assume symmetry only in the three argument positions. For example, \(f(i,i,j)=f(j,i,i)\), but \(f(i,i,j)\) and \(f(j,j,i)\) may differ. With no bound on the domain size, we face two questions. Can an irreducible tractable signature occupy three or more dimensions? How can we construct projections and changes of inputs in arbitrary dimension without designing separate gadgets for each domain size? We use the symmetry of \(f\) to determine which matrices our gadgets can realize.

\paragraph*{Independent work.}
We submitted an earlier version of this paper to STACS on October~12, 2026. Li independently established a dichotomy for real algebraic symmetric ternary signatures on domain four~\cite{Li26Four} and subsequently for real symmetric signatures of arbitrary arities on every fixed finite domain~\cite{Li26All}. The latter gives the same tractability criterion in the single-ternary setting.

\Needspace{10\baselineskip}
\paragraph*{Our result.}
We allow complex algebraic unary signatures and impose no invariance under permutations of the domain elements.

\begin{theorem}\label{thm:intro}
Let \(f\) be a fixed real algebraic symmetric ternary signature on a finite domain. If a real orthogonal change of coordinates writes its cubic as a sum of terms \(cx^3\) and \(d(y^3-3yz^2)\) on disjoint sets of coordinates, then \(\Holantstar(f)\) is in \(\FP\). Otherwise it is \(\shP\)-hard under polynomial-time Turing reductions. The criterion is decidable.
\end{theorem}

\begin{figure}[H]
\centering
\begin{tikzpicture}[x=1cm,y=1cm,thick,
  gate/.style={circle,draw=black!85,fill=black!6,inner sep=0pt,minimum size=6mm},
  pin/.style={rectangle,draw=black!75,rounded corners=1pt,fill=white,inner sep=0pt,minimum size=5mm},
  lab/.style={font=\small,inner sep=2pt}]
  \draw (-1,0) node[left,lab] {\(i\)} -- (1,0) node[right,lab] {\(j\)};
  \draw (0,0) -- (0,1);
  \node[gate] at (0,0) {\(f\)};
  \node[pin] at (0,1) {\(x\)};
  \node at (0,-.7) {\(A(x)\)};
  \foreach \offset/\first/\second/\start/\finish in {4.1/x/y/i/j,8.9/y/x/j/i}{
    \begin{scope}[xshift=\offset cm]
      \draw (-1.52,0) node[left,lab] {\(\start\)} -- (1.52,0) node[right,lab] {\(\finish\)};
      \node[above,lab] at (0,0) {\(k\)};
      \foreach \pos/\unary in {-.70/\first,.70/\second}{
        \draw (\pos,0) -- (\pos,1);
        \node[gate] at (\pos,0) {\(f\)};
        \node[pin] at (\pos,1) {\(\unary\)};
      }
    \end{scope}
  }
  \node at (4.1,-.7) {\(A(x)A(y)\)};
  \node at (8.9,-.7) {\(A(y)A(x)=(A(x)A(y))^T\)};
\end{tikzpicture}
\caption{A slice, a two-vertex path, and its reversal. The indices at the ends specify the order of the open edges.}\label{fig:paths}
\end{figure}
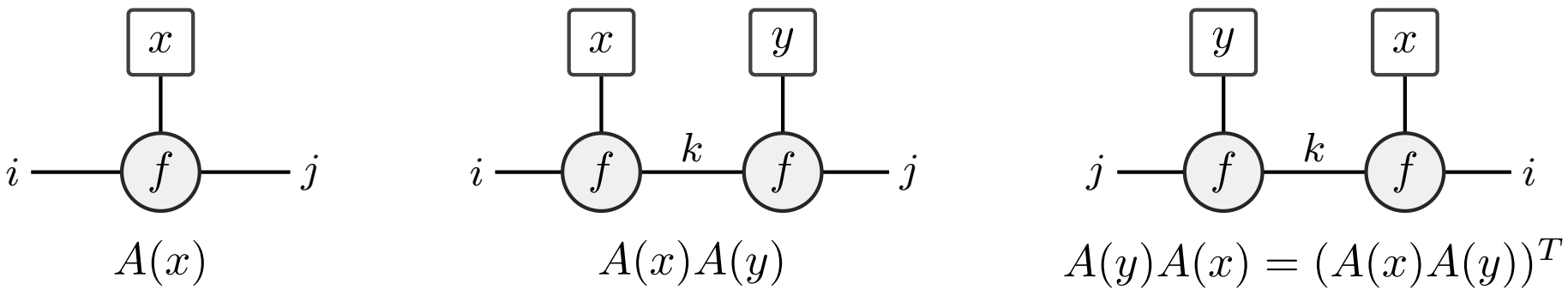

\paragraph*{Which matrices can a path realize?}
Attach a unary signature \(x\) to one input of \(f\), leaving two edges open. The resulting binary gadget is a matrix, the \emph{slice} \(A(x)\). Joining two such gadgets sums over the shared edge label \(k\), which gives the matrix product.
\[
 A(x)_{ij}=\sum_a x_a f(a,i,j),\qquad
 (A(x)A(y))_{ij}=\sum_k A(x)_{ik}A(y)_{kj}.
\]
Reading the path in reverse order transposes the product (\cref{fig:paths}). Each slice is symmetric, but two slices need not commute. Which linear transformations can we realize by choosing the unaries and composing these paths?

To see why this matters, write \(p_f(v)=f(v,v,v)\) for the cubic of \(f\), extending \(f\) by trilinearity. Attaching a matrix \(M\) to each input gives a signature \(g=M^{\ot3}f\) with
\[
 p_g(v)=p_f(M^Tv).
\]
A projector restricts the cubic to a smaller space. An invertible matrix then changes the inputs on that space. For instance, suppose we can obtain the Boolean cubic \(x^2y\). Its three nonzero entries are all \(1/3\), one for each position of the unique \(y\). On a cubic graph, the edges labeled \(y\) therefore form a perfect matching. Counting perfect matchings remains \(\shP\)-hard even on cubic bipartite graphs~\cite{DL92}. Our task is to realize such restrictions and substitutions using gadgets and interpolation.

\paragraph*{Where the algorithm works.}
In the coordinates of \cref{thm:intro}, each nonzero entry of the transformed signature lies in one line block \(cx^3\) or one harmonic plane block \(d(y^3-3yz^2)\). Unused coordinates form a zero block. Along an edge, the two endpoints must agree on the block. Thus each connected component containing a ternary vertex reduces to a sum of one-dimensional and tractable Boolean problems. \Cref{thm:main} gives the precise normal form and \cref{rem:decidable} explains how to recognize it. \Cref{sec:equivalent} gives equivalent matrix and tensor criteria and proves closure under tensor products (\cref{rem:tensor-products}).

For hardness, discard the unused directions. The remaining real slices have no common kernel, yet each can still be singular. This distinction determines which matrices we can build.

\paragraph*{Every real slice is singular.}
Choose a slice \(B\) of maximum rank. No perturbation \(B+tA(y)\) can increase the rank. In the splitting into the image and kernel of \(B\), this forces a Schur complement to vanish. The resulting identities give a nonzero matrix \(C\) on the image of \(B\) with \(C^2=0\). On this image we can realize \(I+C\). Its powers are \(I+kC\), so interpolation lets us vary the shear parameter \(k\). Combining these shears with their transposes lets us scale two orthogonal subspaces by \(t\) and \(t^{-1}\).

Under these scalings, different parts of the cubic acquire different powers of \(t\). Extracting coefficients isolates a nonzero signature with exactly one input in a subspace \(X\) and two in its orthogonal complement \(Y\). On a cubic graph, the edges labeled in \(X\) form a perfect matching in every nonzero assignment. The remaining issue is that different labels within \(X\) and \(Y\) can contribute different weights, even with cancellations. In \cref{sec:xyy} we use a maximum on the unit sphere and spectral projection to recover the matching count up to a known nonzero factor. \Cref{sec:maxrank} constructs the required support pattern.

\paragraph*{Some real slice is invertible.}
Let \(B=A(e)\) be invertible. Path interpolation supplies \(B^{-1}\). Writing \(C_y=B^{-1}A(y)\), we obtain the first identity below by linearity and the other two by symmetry.
\[
 B^{-1}A(e+ty)=I+tC_y,\qquad C_ye=y,\qquad C_yz=C_zy.
\]
Thus \(y\circ z=C_yz\) defines a commutative multiplication with unit \(e\). Varying the unary traces a path through the identity. We study the Zariski closure of the group generated by the invertible path matrices and their reversals.

On each orthogonally irreducible block, the matrices commuting with all \(C_y\) and \(C_y^T\) determine which complex space to use (\cref{lem:commutant}). In real type we complexify the block. In complex type a matrix \(J\) with \(J^T=-J\) and \(J^2=-I\) acts as multiplication by \(i\), so the complex dimension is half the real dimension.

The Lie algebra records how matrices in the group can vary near the identity. Write the paths as \(I+tL_y\), with \(L_y=C_y\) in real type and a change of parameters in complex type. Their tangent vectors at zero give \(L_y\). Translating the tangents back to the identity and differentiating gives \(-L_y^2\). The multiplication then yields a nonzero symmetric trilinear map whose operators, obtained by fixing two arguments, lie in the Lie algebra. This property is called nonzero \emph{second prolongation}. A classical classification leaves four possibilities~\cite{HM05,FH12}. The unit and commutativity force the full general linear group on the chosen complex space.

Why does a conclusion about a closure suffice for exact counting? Chevalley's constructibility theorem gives an open set of exact finite products. Every group element is a product of two elements of this set, and algebraic targets admit algebraic parameters (\cref{lem:words}). This gives invertible input changes and projections. For any nonzero algebraic orthogonal projector \(P\) on this space, spectral interpolation recovers \(P\) as the top-eigenspace projector of \(I+P\).

On a real-type block of dimension at least two, we obtain \(x^2y\) on two domain elements. On a complex-type block of complex dimension at least two, we obtain \(\Rea(z^2w)\) on four real domain elements, with the support pattern of \cref{sec:xyy}. Only lines and harmonic planes remain. Both hardness reductions use finitely many fixed unary signatures.

\section{Preliminaries}\label{sec:prelim}
\subsection{Holant Problems}\label{sec:model}
Write \([q]=\{1,\ldots,q\}\) for \(q\ge1\). A signature of arity \(r\) on \([q]\) is a function \([q]^r\to\C\). A signature grid is a finite graph \(G=(V(G),E(G))\) with a signature \(f_v\) of arity \(\deg(v)\) at each vertex. Loops count twice towards the degree, and parallel edges are allowed. Its value is
\begin{equation}\label{eq:holant}
Z(G)=\sum_{\sigma:E(G)\to[q]}
\prod_{v\in V(G)}f_v\bigl(\sigma|_{E(v)}\bigr).
\end{equation}
Here \(E(v)\) lists the edges incident to \(v\) in input order, with each loop listed twice, and \(\sigma|_{E(v)}\) is the tuple of labels assigned to those edges by \(\sigma\). The problem \(\Holant(\mathcal F)\) evaluates grids using \(\mathcal F\); for one signature, write \(\Holant(f)=\Holant(\{f\})\). If \(\mathcal U\) is the set of all unary signatures on \([q]\), then \(\Holantstar(f)=\Holant(\{f\}\cup\mathcal U)\), following the Holant framework \cite{CLX11}.

We evaluate grids exactly and use polynomial-time Turing reductions. All signature values in complexity statements are algebraic. On the tractable side, the algorithm works for every fixed number field \(K\subseteq\C\) containing the entries of \(f\). Unary entries lie in \(K\), and their encoding lengths count towards the input size. On the hard side, we exhibit a fixed finite set \(\mathcal U_f\) of complex algebraic unaries. The field generated over \(\Q\) by the entries of \(f\) and \(\mathcal U_f\) depends only on \(f\) and may extend the field generated by \(f\) alone. Reductions may likewise use a fixed extension of the input field for auxiliary constants.

A fixed finite set \(\mathcal S\) of signatures is \emph{available} from \(f\) if
\[
 \Holant(\{f\}\cup\mathcal S\cup\mathcal U)\le_T\Holantstar(f)
\]
and, for every fixed finite unary set \(U\), the reduction restricts to
\[
 \Holant(\{f\}\cup\mathcal S\cup U)\le_T\Holant(\{f\}\cup U')
\]
for some fixed finite unary set \(U'\) depending only on \(f,\mathcal S,U\). Availability is a joint requirement. A single grid may use all signatures in \(\mathcal S\) with arbitrary multiplicities.

A \emph{gadget} is a signature grid with ordered dangling edges. Summing over internal edge labels defines a signature on those edges. Substituting a fixed gadget for its signature preserves the partition function. For binary signatures, serial composition multiplies matrices and reversal transposes them. An unmodified edge supplies the identity.

Our reductions eliminate auxiliary signatures in reverse order of construction. At each stage, gadget substitution or interpolation changes only the designated occurrences and leaves all other vertices in place. Thus we can eliminate a signature built from earlier ones even when those earlier signatures also occur elsewhere in the grid. A fixed number of such stages preserves polynomial running time and the finite-unary guarantee above.

\subsection{Signature Notation}\label{sec:tensors}
Let \(V=\R^q\), with standard basis \(e_1,\ldots,e_q\) and the Euclidean inner product. Regard a real ternary signature as a tensor in \(V\ot V\ot V\); symmetric signatures form the subspace \(\Sym^3(V)\) invariant under input permutations. Its trilinear extension is \(f(x,y,z)=\sum_{i,j,k=1}^{q}f(i,j,k)x_i y_j z_k\), and its homogeneous cubic is \(p_f(x)=f(x,x,x)\). Thus \(f(e_i,e_j,e_k)=f(i,j,k)\). The sum is over ordered triples, so the coefficient of \(x_i^2x_j\) for \(i\ne j\) is \(3f(i,i,j)\).

Write \(\End(V)\) for linear maps \(V\to V\), represented by \(q\times q\) matrices. Attaching a unary signature \(x\in V\) to one input of \(f\) sums over that input with weights \(x_i\). The resulting binary signature is the \emph{slice} \(A(x)\in\End(V)\), whose entries are \(A(x)_{jk}=\sum_{i=1}^q x_i f(i,j,k)\). Thus \(y^TA(x)z=f(x,y,z)\). Symmetry of \(f\) makes every slice real symmetric and gives \(A(x)y=A(y)x\). Slices depend linearly on \(x\); in particular, writing \(A_i=A(e_i)\), we have \(A(x)=\sum_i x_iA_i\).

For a binary signature \(M=(M_{ia})\), connect its second input to \(f\), summing over the label \(a\), and leave its first input, labeled \(i\), external. Applying \(M\) in all three positions gives \(g=M^{\ot3}f\), explicitly,
\[
g(i,j,k)=\sum_{a,b,c=1}^{q}M_{ia}M_{jb}M_{kc}f(a,b,c).
\]
Consequently, \(p_g(x)=p_f(M^Tx)\). If \(M\) is available, attaching it to every input gives a reduction from \(\Holantstar(g)\) to \(\Holantstar(f)\).

A \emph{holographic transformation} changes vertex signatures and edge signatures simultaneously while preserving the Holant value \cite{Val08}. Regard each edge as a binary equality signature with matrix \(I_q\). For an invertible matrix \(M\), replace every vertex signature \(h\) of arity \(r\) by \(M^{\ot r}h\), and every edge signature by \(M^{-T}I_qM^{-1}\), where \(M^{-T}=(M^{-1})^T\). The edge transformation cancels the vertex transformations at each incidence, preserving the value. Attaching an available matrix, as above, changes the vertex signatures while retaining equality edges.

We mainly use a real orthogonal matrix \(Q\), meaning \(Q^TQ=I_q\), and take \(M=Q^T\). The transformed edge signature is \(Q^TI_qQ=I_q\), so equality is unchanged. The ternary signature becomes \(g=(Q^T)^{\ot3}f\), with \(p_g(\xi)=p_f(Q\xi)\), and each unary \(u\) becomes \(Q^Tu\). Since all unary signatures are available and this map is invertible, an algebraic \(Q\) gives polynomial-time equivalence between \(\Holantstar(f)\) and \(\Holantstar(g)\). All edge contractions here are bilinear, without complex conjugation.

For \(x,y\in V\), write \(f(\,\cdot\,,x,y)\) for the vector whose \(i\)th coordinate is \(f(e_i,x,y)\). The \emph{mode support} is \(\operatorname{supp}_{\mathrm{mode}}(f)=\spanop_\R\{f(\,\cdot\,,x,y):x,y\in V\}\); it records the directions used by \(f\). Its orthogonal complement consists of the vectors \(z\) for which \(f(z,x,y)=0\) for every \(x,y\), equivalently \(A(z)=0\). We call \(f\) \emph{concise} if its mode support is all of \(V\), so no domain direction can be deleted after an orthogonal holographic transformation. By \(A(x)z=A(z)x\), this is also equivalent to the slices having no common kernel. Let \(S\) be this support. Choose a real orthogonal matrix \(Q\) whose first \(\dim S\) columns span \(S\). The holographic transformation \(g=(Q^T)^{\ot3}f\) makes \(g\) vanish whenever an input lies outside the first \(\dim S\) domain elements. On a connected component containing a ternary vertex, delete the unused domain elements and restrict each transformed unary to the remaining ones. This preserves the Holant value and gives a concise signature on a smaller domain. A component with no ternary vertex is a single edge joining two unaries \(u,v\), with value \(u^Tv\).

An orthogonal decomposition \(V=\bigoplus_j V_j\) splits \(V\) into mutually orthogonal subspaces. We write \(f=\bigoplus_j f_j\), where \(f_j=f|_{V_j^3}\), if \(f(x,y,z)=0\) whenever the arguments lie in these subspaces and are not all in the same one. Equivalently, every slice is block diagonal with respect to this decomposition. Indeed, vanishing mixed terms imply that every slice preserves each \(V_j\). Conversely, if every slice preserves these subspaces, then for \(x\in V_i\), \(y\in V_j\) with \(i\ne j\), symmetry gives \(A(x)y=A(y)x\). The two sides lie in \(V_j\) and \(V_i\), respectively, so both are zero, and hence \(f(x,y,z)=0\) for all \(z\). A nonzero symmetric ternary signature is \emph{orthogonally irreducible} if it admits no such decomposition with two or more positive-dimensional summands.

\Needspace{16\baselineskip}
\section{Main Result}\label{sec:tractable}\label{sec:statement}
A \emph{real orthonormal coordinate system} is an orthonormal basis of \(\R^q\), given by the columns of a real orthogonal matrix \(Q\). Writing \(v=Q\xi\), the corresponding holographic transformation gives \(p_g(\xi)=p_f(Q\xi)\), as in \cref{sec:tensors}.

\begin{theorem}\label{thm:main}
Fix \(q\ge1\) and a real algebraic symmetric ternary signature \(f\) on \([q]=\{1,\ldots,q\}\). If there exist nonnegative integers \(s,t\) with \(s+2t\le q\), a real orthogonal matrix \(Q\in\R^{q\times q}\), and nonzero real coefficients \(c_1,\ldots,c_s\) and \(d_1,\ldots,d_t\) such that
\begin{equation}\label{eq:normal}
p_f(Q\xi)=\sum_{a=1}^{s}c_ax_a^3+
\sum_{b=1}^{t}d_b(y_b^3-3y_bz_b^2)
\end{equation}
for every \(\xi=(x_1,\ldots,x_s,y_1,z_1,\ldots,y_t,z_t,w)\in\R^q\), where \(w\in\R^{q-s-2t}\), then \(\Holantstar(f)\) is in \(\FP\). Otherwise a finite set \(\mathcal U_f\) of complex algebraic unary signatures makes \(\Holant(\{f\}\cup\mathcal U_f)\) \(\shP\)-hard under polynomial-time Turing reductions.
\end{theorem}

The matrix \(Q\) in the theorem specifies an orthogonal holographic transformation preserving the equality signature \(I_q\). Condition \eqref{eq:normal} says that the transformed signature is a direct sum on disjoint domain blocks. Each \(c_ax_a^3\) gives a domain-1 \emph{line block}. Each pair \((y_b,z_b)\) gives a Boolean signature \([d_b,0,-d_b,0]\), indexed by Hamming weight, called a \emph{harmonic block}. Mixed entries vanish. The unused \(w\)-coordinates form a \emph{zero block}, and empty sums give the zero signature. The algorithm is proved in \cref{prop:algorithm}; the hardness branches in \cref{thm:singular,thm:regular}. Their assembly is given in \cref{sec:assembly}.

\begin{remark}\label{rem:decidable}
By the transfer principle for real closed fields, every nonempty set defined by polynomial equalities and inequalities with real algebraic coefficients, allowing quantifiers, contains a point with real algebraic coordinates \cite[Sections~5.1--5.2]{BCR98}. This applies to the sphere maxima below; complex coordinates are handled by separating real and imaginary parts. Throughout the following lemmas and theorems, unless stated otherwise, auxiliary choices in reductions are algebraic, availability preserves finite unary sets as in \cref{sec:model}, and hardness is witnessed by a fixed finite set of algebraic unary signatures.

The condition in \eqref{eq:normal} is decidable. For each of the finitely many pairs \((s,t)\) with \(s+2t\le q\), the coefficient identities, orthogonality equations, and nonvanishing conditions form a finite system of polynomial equalities and inequalities over the real algebraic numbers. Quantifier elimination decides whether this system has a real solution \cite{BCR98}. A more direct test follows from \cref{thm:structure}. Determining these constants for fixed \(f\) is preprocessing independent of the input grid.
\end{remark}

\begin{proposition}\label{prop:algorithm}
Let \(f\) be a fixed real algebraic symmetric ternary signature. If \(f\) satisfies \eqref{eq:normal}, then \(\Holantstar(f)\) can be computed in polynomial time.
\end{proposition}
\begin{proof}
Choose \(Q,c_a,d_b\) in \eqref{eq:normal} to be real algebraic by \cref{rem:decidable}. Apply the orthogonal holographic transformation \(g=(Q^T)^{\ot3}f\), replacing every unary \(u\) by \(Q^Tu\). The signature \(g\) is a direct sum of domain-1 signatures of value \(c_a\) and Boolean signatures \(g_b=[d_b,0,-d_b,0]\), where the four entries are indexed by Hamming weight.

In a connected component containing a ternary vertex, every nonzero assignment uses one common block. Indeed, the labels on the three incident edges at each ternary vertex must lie in one block, and a shared edge forces adjacent ternary vertices to use the same block. Unary vertices are leaves, so connectivity propagates this choice to the whole component. Its Holant value is therefore the sum, over all blocks, of the values obtained by restricting every signature to that block.

On a domain-1 block, multiply the vertex and unary values. On a domain-2 block, \(g_b\) satisfies \((g_b)_0+(g_b)_2=(g_b)_1+(g_b)_3=0\), so \(\Holantstar(g_b)\) is polynomial-time computable by \cite[Theorem~4.1, class~3]{CLX11}. Since \(q\) is fixed, the component values and their product can be computed in polynomial time using exact arithmetic in a fixed number field.
\end{proof}

\section{Interpolation}\label{sec:interpolation}

We use interpolation to obtain binary signatures and to extract coefficients. A parameter family is \emph{uniformly available} if, for every fixed \(k\), a polynomial-time reduction handles any \(k\) parameter values jointly, each with arbitrary multiplicity. The values may vary with the grid, and their encoding lengths count towards the input size. For any fixed finite set of input unaries, the oracle unary set can be fixed independently of the parameter values.

For a real symmetric matrix \(B\), let \(P_\lambda\) be its orthogonal \(\lambda\)-eigenspace projector. Its image projector is \(P_B=\sum_{\lambda\ne0}P_\lambda\), and its pseudoinverse is \(B^+=\sum_{\lambda\ne0}\lambda^{-1}P_\lambda\); the sums range over distinct nonzero eigenvalues.

\begin{lemma}\label{lem:spectral}
Let \(B\in\R^{q\times q}\) be a fixed real algebraic symmetric matrix available as a binary signature from \(f\). Then \(P_B\) and \(B^+\) are available from \(f\). If \(B\succeq0\) and \(B\ne0\), then \(P_{\lambda_{\max}(B)}\) is also available.

Consequently, the orthogonal projector onto \(\im M\) is available for every fixed real algebraic matrix \(M\) available as a binary signature from \(f\).
\end{lemma}
\begin{proof}
We adapt Dyer--Greenhill path interpolation \cite[Lemma~3.4]{DG00}. For a fixed grid with \(N\ge1\) designated binary vertices, let \(Z(T)\) be its value when all designated vertices carry \(T\). Replacing them by paths gives \(Z(B^k)=\sum_\mu a_\mu\mu^k\) for positive integers \(k\), where \(\mu\) ranges over distinct nonzero products of \(N\) eigenvalues. There are polynomially many such products for fixed \(q\), so Vandermonde interpolation recovers all \(a_\mu\). Then \(Z(P_B)=\sum_\mu a_\mu\) and \(Z(B^+)=\sum_\mu a_\mu\mu^{-1}\). For nonzero \(B\succeq0\), the coefficient \(a_{\lambda_{\max}(B)^N}\) gives its top-eigenspace projector. Applying the image-projector conclusion to \(MM^T\) proves the last claim. The zero case is immediate; details are in \cref{app:interpolation}.
\end{proof}

\begin{lemma}\label{lem:shear-parameters}
Suppose \(C^2=0\) and the fixed binary signature \(I+C\) is available. Then the family \(I+sC\) is uniformly available for algebraic \(s\) in a fixed number field.
\end{lemma}
\begin{proof}
Since \((I+C)^k=I+kC\) for \(k\ge1\), nonempty paths provide positive integer parameters. With \(N_j\) occurrences at each parameter \(s_j\), the Holant value has degree at most \(N_j\) in \(s_j\). Interpolation on \(s_j=1,\ldots,N_j+1\) gives a uniform polynomial-time reduction for any fixed number of parameters.
\end{proof}

\begin{lemma}\label{lem:coefficient}
Let \(T(t)=\sum_{j=a}^{b}t^jT_j\) be a fixed-degree Laurent polynomial family of signatures, uniformly available at nonzero rational parameters. Then \(T_b\) is available. If \(a\ge0\), \(T(0)\) is also available. The conclusions are uniform in any fixed number of additional parameters.
\end{lemma}
\begin{proof}
For \(N\) occurrences of \(T(t)\), the Holant value \(Z(t)\) has Laurent exponents in \([aN,bN]\); the exponent \(bN\) forces every occurrence to contribute \(T_b\), so its coefficient is the value for \(T_b\), and \(Z(0)\) gives the value for \(T(0)\) when \(a\ge0\). Interpolating \(t^{-aN}Z(t)\) at \(O(N)\) nonzero integers computes both, uniformly in any fixed number of additional parameters.
\end{proof}

In applications of \cref{lem:coefficient}, scaling subspaces assigns powers of \(t\) to signature entries, and interpolation extracts the part of highest weight. The next lemma constructs such scalings from \emph{shears}: matrices \(I+sC\) with \(C^2=0\). We call the families for \(C\) and \(C^T\) \emph{paired shears}. For example, \(C=\begin{psmallmatrix}0&1\\0&0\end{psmallmatrix}\) gives the shear \((a,b)\mapsto(a+sb,b)\).

For a real matrix \(C\) on a Euclidean space \(U\), write \(L=\im C\), \(R=\im C^T\), and \(Z=(L+ R)^\perp\). In the next lemma and its proof, \(I_U\) is the identity on \(U\); all operators and inverses act on \(U\) and are extended by zero outside it.

\begin{lemma}\label{lem:square-zero}
Let \(C\ne0\) be fixed with \(C^2=0\). If \(I_U+C\) and its transpose are available, then \(L\perp R\), and the family
\begin{equation}\label{eq:torus}
D(t)=tI_L\oplus t^{-1}I_R\oplus I_Z,\qquad t\in\Q\setminus\{0\},
\end{equation}
is uniformly available.
\end{lemma}
\begin{proof}[Proof sketch]
Since \(\im C\subseteq\ker C=(\im C^T)^\perp\), choose a thin singular-value decomposition \(C=L_0\Sigma R_0^T\) with orthogonal column spaces \(L,R\). To normalize \(\Sigma\) and obtain \(N=L_0R_0^T\), compose paired shears:
\[
[t^0](I_U+t^{-1}C)(I_U+st^2C^T)(I_U-t^{-1}C)=I_U-sCC^TC.
\]
The product extends polynomially to \(t=0\), so \cref{lem:coefficient} makes its constant term available. Replacing \(s\) by \(-s\) gives shears for \(CC^TC=L_0\Sigma^3R_0^T\); iteration gives powers \(\Sigma^{3^j}\). For the distinct positive singular values \(\tau_1,\ldots,\tau_d\), solve \(\sum_{j=0}^{d-1}a_j\tau_i^{3^j}=1\) for \(1\le i\le d\). This generalized Vandermonde system is nonsingular, as proved in \cref{app:interpolation}. Thus \(\sum_j a_j\Sigma^{3^j}=I\), and composing the corresponding shears gives \(I+sN\) and its transpose.

On each paired \(L,R\) coordinate, the product \(W(t)=(I+tN)(I-t^{-1}N^T)(I+tN)\) is \(\begin{psmallmatrix}0&t\\-t^{-1}&0\end{psmallmatrix}\); it fixes \(Z\). The inverse \(W(1)^{-1}=(I-N)(I+N^T)(I-N)\) is available since its factors belong to these shear families. Thus \(W(t)W(1)^{-1}=D(t)\). Full details are in \cref{app:interpolation}.
\end{proof}

\section{Singular Slices}\label{sec:singular}

Conciseness does not guarantee an invertible slice: an example is given in \cref{app:singular}. This section proves hardness whenever all slices are singular.

We first establish one hard signature form in arbitrary dimension. It will be the endpoint both of the singular-slice analysis and of the regular complex-type analysis.

\subsection{A Hard Signature Form}\label{sec:xyy}

For an orthogonal decomposition \(V=X\oplus Y\), support only on permutations of \(X\ot Y\ot Y\) means that, in adapted orthonormal coordinates, each nonzero signature entry has one \(X\) input and two \(Y\) inputs.

\begin{theorem}\label{thm:xyy}
Let \(V=X\oplus Y\) be a real orthogonal decomposition, and let \(f\in\Sym^3(V)\) be a nonzero real algebraic symmetric ternary signature. If \(f\) is supported only on permutations of \(X\ot Y\ot Y\), then \(\Holantstar(f)\) is \(\shP\)-hard.
\end{theorem}
\begin{proof}[Proof sketch]
An orthogonal holographic transformation makes \(X,Y\) disjoint subdomains. Define \(B(y,z)=f(\,\cdot\,,y,z)\in X\), and choose a unit \(y\in Y\) maximizing \(c=\norm{B(y,y)}>0\), with \(B(y,y)=cx\) and \(\norm{x}=1\). The spectral theorem applied to the real symmetric forms \(\ip{v}{B(\,\cdot\,,\,\cdot\,)}\) gives \(\norm{B(a,b)}\le c\) for unit \(a,b\). Hence \(B_y:z\mapsto B(y,z)\) has largest singular value \(c\), attained at \(y\).

Let \(E=\ker(B_y^TB_y-c^2I_Y)\), the right singular subspace for \(c\); then \(J_0=B_y|_E/c:E\to X\) is an isometry. The top-eigenspace projector \(P\) of \(A(y)^2\) restricts \(f\) to \(J_0(E)\oplus E\), preserving \(f(x,y,y)=c\); it is available by \cref{lem:spectral}. If \(\dim E=1\), label \(x,y\) by \(1,0\) to obtain the Boolean signature \(c\ExactOne\), where \(\ExactOne\) is one exactly when precisely one input is \(1\). It counts perfect matchings on cubic graphs.

If \(\dim E\ge2\), take a unit \(z\in E\cap y^\perp\) and put \(x_z=J_0z\). The sphere maximum forces \(B(z,z)=-cx\). By polarization, \((PA(z)P)^2/c^2\) projects onto \(\spanop(x,x_z,y,z)\). In these coordinates the only nonzero unordered entries are \(f(x,y,y)=c\), \(f(x,z,z)=-c\), and \(f(x_z,y,z)=c\).

A complex holographic transformation gives two copies of \((c/2)\ExactOne\). Each edge forces its endpoints into opposite copies, preserves the matching label, and contributes a factor of \(2\). Thus on a cubic bipartite graph with \(n\) vertices, \(m\) edges, and \(k\) connected components, each perfect matching contributes \(2^m(c/2)^n2^k\), with two choices of the bipartition per component. Counting these matchings is \(\shP\)-hard~\cite[Theorem~6.2(1)]{DL92}. \Cref{app:singular} gives the extremal argument, projectors, and change of basis.
\end{proof}

\subsection{Maximum-Rank Slices}\label{sec:maxrank}

\begin{theorem}\label{thm:singular}
Let \(f\in\Sym^3(V)\) be a nonzero concise real algebraic symmetric ternary signature. If every real slice \(A(y)\) is singular, then \(\Holantstar(f)\) is \(\shP\)-hard.
\end{theorem}
\begin{proof}[Proof sketch]
We construct an available nonzero signature of the form in \cref{thm:xyy}. Choose a maximum-rank slice \(B=A(e)\), and use an orthogonal holographic transformation to put \(V=U\oplus K\), where \(U=\im B\), \(K=\ker B\), and \(B_U=B|_U\) is invertible. Write \(A(y)=\begin{psmallmatrix}D_y&E_y\\E_y^T&H_y\end{psmallmatrix}\). For \(t\) sufficiently close to zero, \(B_U+tD_y\) is invertible. Since \(B+tA(y)\) cannot have larger rank than \(B\), block Gaussian elimination makes its lower block, the Schur complement, vanish:
\[
tH_y-t^2E_y^T(B_U+tD_y)^{-1}E_y=0.
\]
Taylor expansion at \(t=0\) gives \(H_y=0\), \(E_y^TB_U^{-1}E_y=0\), and \(E_y^TB_U^{-1}D_yB_U^{-1}E_y=0\), by comparing the coefficients of \(t,t^2,t^3\).

For \(k\in K\), symmetry now makes \(A(k)\) supported on \(U\). Set \(Q_k=A(k)|_U\) and \(C_k=B_U^{-1}Q_k\). Using \(E_yk=Q_ky\), the last two identities yield
\[
C_k^2=0,\qquad C_kC_l+C_lC_k=0,\qquad
f(y,C_ky,C_ky)=0\quad(k,l\in K,\ y\in U).
\]
Conciseness gives a nonzero \(C=C_k\). By \cref{lem:spectral}, the projector \(P_U\) and \(B^+\) are available. Thus so are \(f_U=P_U^{\ot3}f\) and the path \(B^+A(e+k)=I_U+C\), extended by zero on \(K\). Its reversal and \cref{lem:square-zero} supply the scaling \(D(t)\) on \(U=L\oplus R\oplus Z\), where \(L=\im C\), \(R=\im C^T\), and \(Z\) is their orthogonal complement in \(U\).

Subscripts such as \(LLR\) retain entries with two \(L\) inputs and one \(R\) input, in any order, and set the rest to zero; for \(f\), they refer to \(f_U\). Substituting \(y+tz\) with \(z\in\ker(C|_U)=L\oplus Z\) into \(f(y,Cy,Cy)=0\), then polarizing, gives \(f(L,L,L\oplus Z)=0\). Here subspace arguments mean vanishing for every choice of vectors in those subspaces. The scaling assigns weights \(1,-1,0\) to \(L,R,Z\); all components of weight greater than one vanish. Hence \cref{lem:coefficient} makes \(G_+=f_{LLR}+f_{LZZ}\), the coefficient of \(t^1\), available.

If \(G_+\ne0\) and \(f_{LZZ}=0\), apply \cref{thm:xyy} with \(X=R,Y=L\). If \(f_{LZZ}\ne0\), choose a unit \(z\in Z\) maximizing \(\|f_{LZZ}(\,\cdot\,,z,z)\|\). The slice of \(G_+\) at \(z\) couples only \(L\) and \(Z\). Its image projector kills \(f_{LLR}\) and preserves a nonzero \(LZZ\) entry by the maximizing condition. We may then apply the same theorem with \(X=L,Y=Z\).

If \(G_+=0\), only \(LRR\) and \(LRZ\) can contain \(L\). Since \(C^T\) sends \(L\) into \(R\) and vanishes on \(R\oplus Z\), the transpose shear gives
\[
 (I_U+sC^T)^{\ot3}f_U=f_U+sH,\qquad H=H_{RRR}+H_{RRZ}.
\]
The key point is that \(H_{RRZ}\) cannot vanish. In paired singular-vector bases, the slice of \(H_{RRZ}\) at the \(Z\)-component of \(e\), restricted to \(R\), has the form \(2S_0-N'^TS_0-S_0N'\) with \(S_0\) invertible and \((N')^2=0\) (\cref{app:singular}). Left multiplication by \(S_0^{-1}\) gives trace \(2\dim L\ne0\). Now \(D(t)^{\ot3}H=t^{-3}H_{RRR}+t^{-2}H_{RRZ}\), so two applications of \cref{lem:coefficient} extract first \(H\) and then \(H_{RRZ}\). Apply \cref{thm:xyy} with \(X=Z,Y=R\).
\end{proof}

\section{Matrix Groups}\label{sec:groups}

An invertible slice \(B=A(e)\) gives normalized slices \(C_y=B^{-1}A(y)\) and available paths \(I+C_y=B^{-1}A(e+y)\). Symmetry gives \(C_ye=y\) and \(C_yz=C_zy\); \cref{sec:regular} verifies these identities and treats invariant subspaces. We show how to make matrices in a generated group available (\cref{lem:words}) and identify that group (\cref{thm:pencil}). The resulting binary signatures implement input substitutions \(p_f(M^Tx)\) while retaining equality edges.

\subsection{Finite Matrix Words}\label{sec:words}

For a finite-dimensional complex vector space \(W\), let \(\GL(W)\) be its group of invertible linear maps, and write \(\GL_d=\GL_d(\C)=\GL(\C^d)\). For a family \(\mathcal B\subseteq\GL_d\), serial composition gives finite products of its members. Allowing inverses gives the abstract group \(\langle\mathcal B\rangle\); imposing all polynomial equations satisfied by this group gives its Zariski closure \(G\) inside \(\GL_d\). The next lemma expresses each algebraic matrix in \(G\) as an exact finite product of members of \(\mathcal B\), at algebraic parameters. This is the step that makes the group elements available as binary signatures.

For example, for fixed matrices \(C_1,\ldots,C_m\), the invertible members of \(I+\sum_i t_iC_i\) have parameter domain \(\mathcal O=\{t\in\C^m:\det(I+\sum_i t_iC_i)\ne0\}\) in the affine space \(\C^m\). A \emph{Zariski-closed} set is a common zero set of polynomials; its complement is open. A variety here is an open subset of such a closed set. The set \(\mathcal O\) is a \emph{principal open set}, specified by one polynomial being nonzero. On \(\C\), a nonempty Zariski-open set is the complement of finitely many points. Density in a variety means that every polynomial vanishing on the subset vanishes on the whole variety. A rational matrix map is \emph{regular} on its parameter domain when its entries admit polynomial denominators nonzero there. Matrix multiplication, inversion on \(\GL_d\), and the finite-product maps used below are regular maps, also called morphisms.

A variety is \emph{irreducible} if it is nonempty and cannot be written as the union of two proper closed subsets. Nonempty open subsets of an irreducible variety are dense and intersect. A nonempty principal open subset of affine space, and each of its finite Cartesian powers, is irreducible; the closure of its image under a regular map is also irreducible. We use algebraic dimension, measured by chains of irreducible closed subsets: it strictly increases under proper inclusion of such subsets, and \(\dim\GL_d=d^2\); see \cite[Tags~004U, 0055, 00OO, and~01OJ]{Stacks}.

A complex algebraic subgroup is a subgroup closed in this topology; connectedness also refers to this topology. A \emph{constructible} set is a finite union of intersections of open and closed sets. Chevalley's theorem says that the image of a regular map of varieties is constructible \cite[Tag~054K]{Stacks}. A dense constructible subset of an irreducible variety contains a nonempty open subset \cite[Tag~005K]{Stacks}. Applied to the product map, these facts give an open set of exact products; intersecting its translates will then reach every element of \(G\).

\Needspace{12\baselineskip}
\begin{lemma}\label{lem:words}
Let \(\mathcal B=\{B(t):t\in\mathcal O\}\subseteq\GL_d(\C)\) be a rational matrix family, regular on a nonempty principal open subset \(\mathcal O\) of affine space. Assume that \(B(t)\) and the defining polynomial of \(\mathcal O\) have algebraic coefficients. Suppose \(I_d\in\mathcal B\), and let \(G\) be the smallest Zariski-closed subgroup containing \(\mathcal B\).

If every fixed finite set of matrices \(B(t)\) at algebraic parameters \(t\in\mathcal O\) is available as binary signatures from \(f\), then every fixed finite set of algebraic matrices in \(G\) is available as binary signatures from \(f\).

The group \(G\) is connected, and every algebraic \(M\in G\) admits a factorization \(M=B(t_1)\cdots B(t_k)\) with algebraic parameters \(t_1,\ldots,t_k\in\mathcal O\).
\end{lemma}
\begin{proof}
We first show that \(G\) is the closure of products of bounded length, which will also prove connectedness. Let \(\mathcal B^j\) be the set of products of \(j\) elements of \(\mathcal B\). Put \(X_0=\{I\}\) and \(X_j=\overline{\mathcal B^j}^{\,\GL_d}\), taking Zariski closure inside \(\GL_d\). Each \(X_j\) is irreducible as a variety, being the closure of the image of \(\mathcal O^j\) under the product map. Since \(I\in\mathcal B\), these are increasing closed sets.
A strict inclusion raises dimension, so \(X_n=X_{n+1}\) for some \(n\le d^2\).
For \(s\in\mathcal B\), right translation gives \(X_ns=\overline{\mathcal B^ns}^{\,\GL_d}\subseteq X_{n+1}=X_n\).
The translate \(X_ns\) is closed, irreducible, and has the same dimension; hence \(X_ns=X_n\). The same invariance holds for \(s^{-1}\).
As \(I\in X_n\), the abstract subgroup generated by \(\mathcal B\) lies in \(X_n\).
Taking closure and using \(X_n\subseteq G\) gives \(G=X_n\), so \(G\) is irreducible as a variety and hence connected.

We next show that every \(M\in G\) is an exact product of at most \(2n\) matrices from \(\mathcal B\). The regular product map \(\mathcal O^n\to G\) has image \(\mathcal B^n\), so Chevalley's theorem makes this image constructible. Its density therefore gives a nonempty open set \(\mathcal V\subseteq\mathcal B^n\).
To write \(M=ab\) with \(a,b\in\mathcal V\), it suffices to find \(a\in\mathcal V\cap M\mathcal V^{-1}\). Translation and inversion preserve open sets, and irreducibility of the variety \(G\) makes this intersection nonempty. Choose such an \(a=Mb^{-1}\); then \(M=ab\in\mathcal B^{2n}\).
If \(n=0\), the group is trivial and the empty word suffices.

Finally, we choose algebraic parameters and deduce availability. For algebraic \(M\), a word decomposition satisfies polynomial equations, the defining nonvanishing condition of \(\mathcal O\) for each factor, and nonvanishing denominator conditions, all with algebraic coefficients. By \cref{rem:decidable}, its parameters can be chosen algebraic. For each matrix in the required fixed finite set, enumerate algebraic tuples until these conditions hold. These factorizations are computed once, independently of the input grid. The factors in all these words form a single finite set, jointly available by hypothesis. Replacing each target matrix by its word therefore implements all targets in the same grid.
\end{proof}

Several families containing \(I\) can be combined into their ordered product, on the principal open set where all denominators and determinants are nonzero. Setting the other factors to \(I\) recovers each family. Thus \cref{lem:words} also handles a family together with its transposes.

\subsection{Affine Families}\label{sec:lie-background}

Consider a differentiable path of orthogonal matrices with \(Q(0)=I\). Writing \(X=Q'(0)\) and differentiating the orthogonality equation at zero gives
\[
 Q(t)^TQ(t)=I\quad\Longrightarrow\quad X^T+X=0.
\]
Thus every tangent direction at the identity is skew-symmetric. Conversely, for every skew-symmetric \(X\), the curve \(\exp(tX)\) is orthogonal and has derivative \(X\) at zero. The nonlinear orthogonality equation has given us a linear space of possible directions.

For a complex algebraic subgroup \(G\le\GL(W)\), its \emph{Lie algebra} \(\mathfrak g=\Lie(G)\subseteq\End(W)\) is the tangent space at the identity. A curve \(\gamma(t)\in G\) with \(\gamma(0)=I\) contributes the direction \(\gamma'(0)\). This complex vector space is closed under the commutator \([X,Y]=XY-YX\). At any other point of the curve, right multiplication by \(\gamma(t)^{-1}\) translates the curve back to the identity. The derivative of \(s\mapsto\gamma(t+s)\gamma(t)^{-1}\) at \(s=0\) is the \emph{right logarithmic derivative} \(\gamma'(t)\gamma(t)^{-1}\in\mathfrak g\).

For example, if \(\gamma(t)=I+tC_y\) lies in \(G\) near zero, this derivative is \(C_y(I+tC_y)^{-1}\). Its value and first derivative at zero put both \(C_y\) and \(C_y^2\) in \(\mathfrak g\). We will use these directions to identify \(G\), then apply \cref{lem:words} to obtain fixed matrices. Paths of varying lengths over a fixed matrix supply the instance-dependent interpolation parameters in \cref{sec:regular}.

A group or Lie algebra \emph{acts irreducibly} on \(W\) if it has no nonzero proper invariant linear subspace. For a connected complex algebraic group, its invariant subspaces are exactly those of its Lie algebra; moreover, \(\dim G=\dim\Lie(G)\) \cite[Chapter~II, Proposition~3.16 and Corollary~3.39]{Milne13}. The first fact transfers irreducibility to \(\mathfrak g\), and the second lets us recover \(G\) by dimension. These Lie algebra calculations identify the group to which the finite-product lemma applies.

To use the classification below, we seek a nonzero symmetric trilinear map whose fixed-two-input operators belong to \(\mathfrak g\). The space of such maps is called its \emph{second prolongation}:
\begin{equation}\label{eq:prolong-def}
\mathfrak g^{(2)}=
\{S\in\operatorname{Hom}(\Sym^3W,W):
S(x,y,\,\cdot\,)\in\mathfrak g\ \text{for all }x,y\in W\}.
\end{equation}
Thus \(S:W^3\to W\) is symmetric and trilinear, and fixing \(x,y\) gives an operator \(z\mapsto S(x,y,z)\) in \(\mathfrak g\). The symmetry of the normalized slices will supply such an \(S\).

The classification uses the following matrix Lie algebras. Write \(\gl(W)=\End(W)\) and \(\slie(W)=\{X:\tr X=0\}\). A nondegenerate alternating form has matrix expression \(\Omega(u,v)=u^TJ_\Omega v\), where \(J_\Omega^T=-J_\Omega\) and \(J_\Omega\) is invertible; thus \(\dim W\) is even. The symplectic algebra is \(\spie(W,\Omega)=\{X\in\End(W):X^TJ_\Omega+J_\Omega X=0\}\); the conformal symplectic algebra is \(\csp(W,\Omega)=\{X\in\End(W):X^TJ_\Omega+J_\Omega X=\lambda J_\Omega\text{ for some }\lambda\in\C\}\).

We use the following classical classification.
\begin{theorem}\label{thm:external-prolong}
If a complex Lie algebra \(\mathfrak g\subseteq\gl(W)\) acts irreducibly on \(W\) and has \(\mathfrak g^{(2)}\ne0\), then it equals \(\gl(W)\), \(\slie(W)\), \(\spie(W,\Omega)\), or \(\csp(W,\Omega)\), for a nondegenerate alternating form in the last two cases.
\end{theorem}
Hwang and Mok prove this as Corollary~1.1.4 in the author version of \cite{HM05}; Fu and Hwang \cite{FH12} give it as Theorem~1.1(1) and define \eqref{eq:prolong-def} in Definition~2.1. The slice identities in \cref{thm:pencil} supply the prolongation and force \(\gl(W)\).

\begin{theorem}\label{thm:pencil}
Let \(W\) be a nonzero complex vector space and let \(y\mapsto C_y\in\End(W)\) be linear. Assume that for some \(e\in W\),
\begin{equation}\label{eq:unit}
C_ye=y,\qquad C_yz=C_zy\qquad(y,z\in W).
\end{equation}
If a connected complex algebraic subgroup \(G\le\GL(W)\) acts irreducibly on \(W\) and contains every invertible \(I+tC_y\), then \(G=\GL(W)\).
In particular, if \(G\) is generated as in \cref{lem:words} and the family satisfies its joint availability hypothesis, then every fixed finite set of invertible algebraic matrices on \(W\) is available from \(f\).
\end{theorem}
\begin{proof}
The identities imply \(C_e=I\).
Set \(\mathfrak g=\Lie(G)\). Applying the right logarithmic derivative calculation above to each path \(I+tC_y\) gives \(C_y,C_y^2\in\mathfrak g\).
Polarization gives
\(C_xC_y+C_yC_x\in\mathfrak g\).
To construct a nonzero second prolongation, define the commutative, possibly nonassociative product \(x\circ y=C_xy\), with unit \(e\). Symmetrizing the three possible outer factors gives the symmetric trilinear map
\begin{equation}\label{eq:S}
S(x,y,z)=x\circ(y\circ z)+y\circ(x\circ z)+z\circ(x\circ y).
\end{equation}
Commutativity gives \(z\circ(x\circ y)=C_{x\circ y}z\), so its fixed-\(x,y\) operator is
\(C_xC_y+C_yC_x+C_{x\circ y}\in\mathfrak g\).
Thus \(S\in\mathfrak g^{(2)}\), and \(S(e,e,z)=3z\) proves it is nonzero.

Since \(G\) is connected, \(G\) and \(\mathfrak g\) have the same invariant subspaces, so \(\mathfrak g\) acts irreducibly on \(W\). Apply \cref{thm:external-prolong}.
The inclusion \(I=C_e\in\mathfrak g\) rules out \(\slie(W)\), since \(\tr I\ne0\), and \(\spie(W,\Omega)\), since \(I^TJ_\Omega+J_\Omega I=2J_\Omega\ne0\).
In the conformal symplectic case there is a linear functional \(\lambda\) such that
\(\Omega(C_yx,z)+\Omega(x,C_yz)=\lambda(y)\Omega(x,z)\).
Taking \(x=e\) gives \(\Omega(y,z)+\Omega(e,C_yz)=\lambda(y)\Omega(e,z)\). Exchange \(y,z\) and subtract, using \(C_yz=C_zy\), to obtain
\(2\Omega(y,z)=\lambda(y)\Omega(e,z)-\lambda(z)\Omega(e,y)\).
The right side is a difference of two bilinear forms of rank at most one, so its rank is at most two. Nondegeneracy forces \(\dim W\le2\), and a nondegenerate alternating form requires even dimension.
In dimension two, \(X^TJ_\Omega+J_\Omega X=(\tr X)J_\Omega\) for every \(X\), so \(\csp(W,\Omega)=\gl(W)\); dimension one is immediate from \(C_e=I\).
Hence \(\mathfrak g=\gl(W)\) and \(\dim G=\dim\mathfrak g=(\dim W)^2\). Thus the closed subgroup \(G\) has the full dimension of the irreducible variety \(\GL(W)\), forcing \(G=\GL(W)\). The availability conclusion follows from \cref{lem:words}.
\end{proof}

The next section verifies this criterion for the groups generated by normalized slices. The available matrices then supply the projections and input substitutions used in the hardness reductions.

\section{Regular Slices}\label{sec:regular}

Assume there is an invertible real slice \(B=A(e)\). Define
\(C_y=B^{-1}A(y)\).
The inverse is available by \cref{lem:spectral}. Serial composition with the slice at unary \(e+y\) gives the binary signature \(I+C_y=B^{-1}A(e+y)\). Thus every fixed algebraic parameter gives an available member of this affine family.
Symmetry gives \(C_ye=B^{-1}A(y)e=B^{-1}A(e)y=y\) and \(C_yz=B^{-1}A(y)z=B^{-1}A(z)y=C_zy\), verifying \eqref{eq:unit}. We first separate the real and complex types in \cref{lem:commutant}; \cref{lem:real-hard,lem:complex-hard} give the corresponding reductions.

\subsection{Commutants}\label{sec:commutant}

To apply \cref{thm:pencil}, we need an irreducible action on a complex vector space. The \emph{commutant}, the set of matrices commuting with every matrix in the family, determines which complex space to use. Write \(\mathcal D=\{X\in\End_\R(V):XC_y=C_yX,\ XC_y^T=C_y^TX\text{ for every }y\in V\}\). We call \(\mathcal D=\R I\) the \emph{real-type} case, and \(\mathcal D=\R I+\R J\), with \(J^T=-J\) and \(J^2=-I\), the \emph{complex-type} case.

Such a \(J\) defines complex scalar multiplication \((a+ib)v:=av+bJv\) on \(V\). Denote this complex vector space by \((V,J)\), with dimension \(n=\frac12\dim_\R V\). On a paired plane, \(J=\begin{psmallmatrix}0&-1\\1&0\end{psmallmatrix}\) sends \((a,b)\) to \((-b,a)\), which is multiplication by \(i\) on \(a+ib\).

\begin{lemma}\label{lem:commutant}
Let \(f\) be orthogonally irreducible and \(B=A(e)\) invertible. The family \(\{C_y,C_y^T:y\in V\}\) acts irreducibly over \(\R\), and \(\mathcal D\) is of real or complex type. In complex type, a real orthonormal basis \((p_j,Jp_j)_{j=1}^n\) gives an orthogonal holographic transformation sending \(f\) to \(\Rea T\) for a complex symmetric trilinear form \(T\) on \(\C^n\).
\end{lemma}
\begin{proof}
A real invariant subspace of the transpose-closed family has an orthogonal projector \(P\) commuting with every \(C_y\). By \eqref{eq:unit},
\(C_{Pe}y=C_yPe=PC_ye=Py\).
Hence \(C_{Pe}=P\) and \(A(Pe)=BP\) is symmetric. Thus \(BP=(BP)^T=PB\), and \(PA(y)=PBC_y=BC_yP=A(y)P\). By \cref{sec:tensors}, these common invariant subspaces give orthogonal signature blocks, so irreducibility forces \(P=0,I\).

The algebra \(\mathcal D\) is closed under transpose. Every symmetric element is scalar, since its eigenspaces are invariant under every matrix in the irreducible family.
If \(\mathcal D\) is nonscalar, it contains a nonzero skew-symmetric \(J\).
Its square is symmetric and scalar, so \(J^TJ=-J^2=\alpha I\) with \(\alpha>0\). Rescaling by \(\alpha^{-1/2}\) gives \(J^2=-I\) and \(J^TJ=I\).
Again \eqref{eq:unit} gives
\(C_{Je}y=C_yJe=JC_ye=Jy\).
Thus \(C_{Je}=J\). Symmetry of \(A(Je)=BJ\) implies \(BJ=-JB\).
Since \(J\) commutes with \(C_y\), it follows that \(A(y)J=-JA(y)\).

To exhaust the possible commutants, we show that there cannot be two independent skew elements \(J,K\) in \(\mathcal D\).
After normalizing \(J\), we have \(JK+KJ=cI\) for some scalar \(c\).
Replacing \(K\) by \(K+(c/2)J\) keeps it nonzero and gives \(JK+KJ=0\); normalize \(K^2=-I\).
The identities \(C_{Je}=J\), \(C_{Ke}=K\) and commutativity give
\(JKe=KJe\). Anticommutation forces \(JKe=0\); invertibility of \(J,K\) then gives \(e=0\), impossible.
Therefore the skew part has dimension one, proving the two alternatives.

Finally anticommutation with the real symmetric slices implies
\(f(Jx,y,z)=f(x,Jy,z)=f(x,y,Jz)\).
On \((V,J)\), define
\(T(x,y,z)=f(x,y,z)-i f(Jx,y,z)\).
We have \(T(Jx,y,z)=f(Jx,y,z)+if(x,y,z)=iT(x,y,z)\). By symmetry the same holds in every position, so \(T\) is complex trilinear with real part \(f\). An orthonormal real basis in \(J\)-paired planes gives the claimed coordinates. For algebraic \(f,e\), these choices can be made algebraically by \cref{rem:decidable}.
\end{proof}

For complex vectors \(u,v\), the Hermitian inner product is \(u^*v=\sum_i\bar u_i v_i\), where \(^{*}\) denotes conjugate transpose. Orthogonality and projections in complex coordinates refer to this form; under realification, the Euclidean inner product is \(\Rea(u^*v)\).

A cubic is \emph{noncubical} if it is not a scalar multiple of the cube of one linear form. The following lemma supplies a two-dimensional restriction and an invertible input substitution. In \cref{lem:real-hard,lem:complex-hard}, available projectors implement the restriction and available binary signatures implement the substitution.

\begin{lemma}\label{lem:binary}
Let \(p\) be a noncubical cubic form with algebraic coefficients over \(\R\) or \(\C\). There is a two-dimensional subspace on which its restriction is noncubical, with an algebraic basis that is orthonormal over \(\R\), or Hermitian orthonormal over \(\C\).
Over \(\C\), the restricted cubic becomes either \(x^2y\) or \(xy(x+y)\) after an invertible algebraic input substitution.
\end{lemma}
The proof, by restriction to a plane and factorization of binary cubics, is in \cref{app:regular}.

\subsection{Real Type}\label{sec:real-type}

\begin{lemma}\label{lem:real-hard}
Under the hypotheses of \cref{lem:commutant}, if \(\mathcal D=\R I\) and \(\dim V\ge2\), then \(\Holantstar(f)\) is \(\shP\)-hard.
\end{lemma}
\begin{proof}
We first make all required invertible algebraic binary signatures available, then obtain a Boolean signature that encodes perfect matchings.
Put \(q=\dim_\R V\). Extend \(A(y)=\sum_i y_iA_i\) and \(C_y=B^{-1}A(y)\) complex linearly to \(y\in\C^q\). Consider over \(\C\) the invertible matrices in the two affine families
\(I+\sum_i t_iC_{e_i}\) and \(I+\sum_i s_iC_{e_i}^T\).
Their product is a rational family on the principal open set where both determinants are nonzero, and it contains the identity.
Let \(G\) be its generated closed group, connected by \cref{lem:words}.
To prove irreducibility, let \(F\subseteq\C^q\) be \(G\)-invariant. For each coefficient matrix \(C\in\{C_{e_i},C_{e_i}^T\}\), choose \(t\ne0\) with \(I+tC\) invertible. Since \(Cv=((I+tC)v-v)/t\), the space \(F\) is invariant under every coefficient matrix.
If a complex matrix \(P+iQ\) commutes with these real matrices, its real and imaginary parts \(P,Q\) belong to \(\mathcal D=\R I\); thus the complex commutant is \(\C I\). The coefficient family is closed under Hermitian adjoints, so \(F^\perp\) is also invariant. The Hermitian projector onto \(F\) therefore lies in \(\C I\) and equals \(0\) or \(I\), proving irreducibility.

For every fixed finite set of algebraic parameters, the paths \(I+C_y=B^{-1}A(e+y)\) and their reversals are available from \(B^{-1}\) and fixed unary slices.
Applying \cref{thm:pencil} gives \(G=\GL(\C^q)\) and makes every fixed finite set of invertible algebraic matrices available from \(f\).
Every fixed real algebraic orthogonal projector \(P\ne0\) is also available: first obtain the positive definite matrix \(I+P\), then take its largest-eigenvalue projector using \cref{lem:spectral}.

The cubic of \(f\) is noncubical: a cube has every slice of rank at most one, contradicting invertibility of \(B\) for \(q\ge2\).
Use \cref{lem:binary} to choose a real plane with an algebraic orthonormal basis and noncubical restriction. Attach its available projector \(P\) to every input of \(f\), then apply an orthogonal holographic transformation placing the plane in the first two coordinates, so \(P=\diag(I_2,0)\).
The algebraic input substitution \(S\in\GL_2(\C)\) from \cref{lem:binary} is realized by attaching the available binary signature \(S^T\oplus I_{q-2}\) to each input.
The resulting Boolean signature has cubic \(x^2y\) or \(xy(x+y)\), and its Holant problem reduces to \(\Holantstar(f)\).

In the latter case \(p(tx,y)=t^2x^2y+txy^2\). For \(N\) ternary vertices, the coefficient of \(t^{2N}\) in the grid value selects \(x^2y\) at every vertex. Interpolate at \(t=\eta^k\) for \(0\le k\le 2N\) using powers of a single available matrix \(\diag(\eta,1,\ldots,1)\) with fixed rational \(\eta>1\).
With \(x,y\) corresponding to domain elements \(0,1\), the cubic \(x^2y\) has signature \(\ExactOne/3\), accounting for its three symmetric entries. Multiplying the value by \(3^N\) gives \(\Holantstar(\ExactOne)\le_T\Holantstar(f)\). On cubic graphs, \(\ExactOne\) counts perfect matchings, which is \(\shP\)-hard by \cite[Theorem~6.2(1)]{DL92}.
\end{proof}

\subsection{Complex Type}\label{sec:complex-type}

In this case \(\dim_\R V=2n\). By \cref{lem:commutant}, a real orthogonal holographic transformation gives \(f=\Rea T\) in complex coordinates on \(\C^n\). Each complex coordinate records a pair of real coordinates, so the Holant domain still has size \(2n\). We describe binary signatures on this real domain by their corresponding complex matrices.

Reorder the real basis as \((p_1,\ldots,p_n,Jp_1,\ldots,Jp_n)\), and identify \(\C^n\) with \(\R^{2n}\) by \(\iota(z)=(\Rea z,\operatorname{Im}z)\). The \emph{realification} of \(L\in\C^{n\times n}\) is the real matrix
\[
\rho(L)=\begin{pmatrix}\Rea L&-\operatorname{Im}L\\ \operatorname{Im}L&\Rea L\end{pmatrix},
\qquad \iota(Lz)=\rho(L)\iota(z).
\]
Write \(p(z)=T(z,z,z)\). We index a real binary signature by a complex coefficient matrix \(R\) using the convention \(R\mapsto\rho(\bar R)\). Since \(\rho(L)^T=\rho(L^*)\), attachment at the three inputs sends \(\Rea p(z)\) to \(\Rea p(R^Tz)\). This convention preserves products and sends reversal to \(R\mapsto R^*\). Unitary coordinate changes give real orthogonal holographic transformations.

\begin{samepage}
\begin{lemma}\label{lem:complex-hard}
Under the hypotheses of \cref{lem:commutant}, suppose \(\mathcal D=\R I+\R J\) and \(\dim_\C(V,J)=n\). If \(n\ge2\), then \(\Holantstar(f)\) is \(\shP\)-hard. For \(n=1\), \(f\) has a single harmonic block in \eqref{eq:normal}, and \(\Holantstar(f)\) can be computed in polynomial time.
\end{lemma}
\end{samepage}
\begin{proof}[Proof sketch]
Write \(H_u=T(u,\,\cdot\,,\,\cdot\,)\). The real slice acts on complex vectors as \(A(u)v=\overline{H_u}\bar v\). Consequently \(A(u)B^{-1}\) is the real binary signature \(\rho(\overline{R_u})\), where \(R_u=H_uH_e^{-1}\); composing the two conjugate-linear maps cancels conjugation. Paths and reversal give the coefficient families \(I+\sum_i t_iR_{\varepsilon_i}\) and \(I+\sum_i s_iR_{\varepsilon_i}^*\), for the standard complex basis \(\varepsilon_i\).

Let \(K\) be the smallest Zariski-closed subgroup of \(\GL_n(\C)\) containing the invertible members of these families; it is connected by \cref{lem:words}. A nonzero proper invariant complex subspace \(F\) would, by adjoint closure, give a proper invariant real subspace \(\iota(\bar F)\) for \(\{C_u,C_u^T\}\), contradicting \cref{lem:commutant}. To verify the identities needed by \cref{thm:pencil}, put \(e'=H_ee\) and \(L_y=R_{H_e^{-1}y}\). Symmetry gives \(L_ye'=H_{H_e^{-1}y}e=y\) and \(L_yz=L_zy\). Hence \(K=\GL_n(\C)\). Finite products from \cref{lem:words}, interpreted through \(R\mapsto\rho(\bar R)\), make every fixed invertible algebraic complex-linear map available as a real binary signature.

For \(n\ge2\), invertibility of \(H_e\) makes \(p\) noncubical. Choose a complex plane with noncubical restriction by \cref{lem:binary}. For its Hermitian projector \(P\), the real projector \(\rho(P)\) is the top-eigenspace projector of the available matrix \(I+\rho(P)\). Restriction and a unitary coordinate change leave four real domain elements. The substitution in \cref{lem:binary} now gives \(\Rea(z^2w)\) or \(\Rea(zw(z+w))\). In the latter case, scaling \(z\) by a real parameter and extracting the highest coefficient as in \cref{lem:real-hard} gives \(\Rea(z^2w)\).

Write \(z=a+ib,w=c+id\). After reordering the real coordinates as \((a,b,c,d)\), the cubic is \((a^2-b^2)c-2abd\). It is nonzero with one input in \(X=\spanop(e_3,e_4)\) and two in \(Y=\spanop(e_1,e_2)\), so \cref{thm:xyy} proves hardness. For \(n=1\), write \(p(z)=\alpha z^3\); a unit complex scalar \(\beta\) with \(\alpha\beta^3=|\alpha|\) gives a plane rotation to a harmonic block, tractable by \cref{prop:algorithm}. Full details are in \cref{app:regular}.
\end{proof}

\begin{theorem}\label{thm:regular}
Let \(f\) be a real algebraic symmetric ternary signature with an invertible real slice on its mode support. If \(f\) satisfies \eqref{eq:normal}, then \(\Holantstar(f)\) can be computed in polynomial time. Otherwise, \(\Holantstar(f)\) is \(\shP\)-hard.
\end{theorem}
\begin{proof}
Decompose the mode support into orthogonally irreducible blocks \(V_j\), choosing algebraic orthonormal bases by \cref{rem:decidable}. Complete them to a basis of \(V\). The corresponding orthogonal holographic transformation sends \(f\) to \(\bigoplus_jf_j\), with zero entries outside the mode support, by \cref{sec:tensors}.
Choose an algebraic \(e\) such that \(B=A(e)\) is invertible on the support. By \cref{lem:spectral}, \(B^+\) is available. For the component \(e_j\) of \(e\) in \(V_j\), the path \(A(e_j)B^+=P_{V_j}\) isolates that block. Attaching it to all inputs gives \(f_j\), extended by zero. Extending its unaries by zero proves \(\Holantstar(f_j)\le_T\Holantstar(f)\), so a hard block proves hardness for \(f\).

Apply \cref{lem:commutant} to each block.
In the real-type case, \(\Holantstar(f_j)\) is \(\shP\)-hard whenever \(\dim V_j\ge2\), by \cref{lem:real-hard}; a one-dimensional block is a domain-1 signature.
In the complex-type case, \cref{lem:complex-hard} gives hardness in complex dimension at least two, while a complex line gives a Boolean harmonic signature after an orthogonal holographic transformation.
These exhaust the commutants. If no hard block occurs, combining the block transformations gives \eqref{eq:normal}, and \cref{prop:algorithm} computes \(\Holantstar(f)\) in polynomial time.
\end{proof}

\section{Proof of the Dichotomy}\label{sec:assembly}

\begin{proof}[Proof of \cref{thm:main}]
If \(f\) has the normal form \eqref{eq:normal}, \cref{prop:algorithm} gives the tractable algorithm.
Otherwise apply a real algebraic orthogonal holographic transformation with matrix \(Q\) and delete unused coordinates to restrict \(f\) to its mode support, as in \cref{sec:tensors}. The restricted signature also lacks \eqref{eq:normal}, since a transformation on the support extends by identity on the unused coordinates; in particular, the support is nonzero.
If every real slice of the restricted signature is singular, \cref{thm:singular} proves hardness. Otherwise \cref{thm:regular} does so. Both branches give a finite algebraic unary witness. Extend these unaries by zero and transform them back by \(Q\) to obtain a finite algebraic unary witness for \(\Holantstar(f)\).
\end{proof}

\Needspace{10\baselineskip}
\section*{AI methodology statement}
We used OpenAI's GPT-5.6 Sol to review the relevant literature and explore proof
strategies. We worked extensively with it on the proofs in the first version
of this paper. In particular, it helped us apply the classification of Lie
algebras with nonzero second prolongation~\cite{FH12,HM05} to show that the
algebraic group in \cref{thm:pencil} is the full general linear group. With assistance from
OpenAI's GPT-6 Astra, we revised the prose and clarified the presentation of
the proofs. We formulated the research question independently, checked and
finalized all claims and proofs, and take full responsibility for the paper.
The~\href{https://github.com/liuchliuch/holant-arbitrary-domain-lean}{\leanIcon\,Lean~formalization}
is available on GitHub.

% References generated from holant-arbitrary-domain.bib with plainurl.bst.

\appendix
\section{Equivalent Characterizations}\label{sec:equivalent}

We give algebraic and tensor-decomposition characterizations of the real block form \eqref{eq:normal}. A \emph{symmetric complex unitary decomposition} expresses a tensor as a weighted sum of tensor cubes of Hermitian-orthonormal vectors; the terminology follows Boralevi, Draisma, Horobe\c t, and Robeva \cite{BDHR17}. For real \(f\), grouping the conjugate vector lines into real lines and harmonic planes recovers the real orthogonal holographic transformation in \eqref{eq:normal}. In the theorem below, (i) gives the algorithmic block structure, (ii) a direct test on the signature table, (iii) the identity used to prove the block structure, and (iv) the decomposition used for tensor products.

\begin{theorem}\label{thm:structure}
For \(f\in\Sym^3(\R^q)\), the following conditions are equivalent.
\begin{enumerate}[(i)]
\item \(f\) has the real orthogonal block form \eqref{eq:normal}.
\item For all \(i,j,k\in[q]\),
\begin{equation}\label{eq:half}
A_iA_jA_k=A_kA_jA_i.
\end{equation}
\item For all \(x,y\in\R^q\),
\begin{equation}\label{eq:central-squares}
[A(x)^2,A(y)]=0.
\end{equation}
\item Over \(\C\),
\begin{equation}\label{eq:udeco}
f=\sum_{r=1}^{m}\lambda_rv_r^{\ot3},\qquad
v_r^*v_\ell=\delta_{r\ell},\qquad \lambda_r\ne0,
\end{equation}
where \(v_r\in\C^q\), \(\lambda_r\in\C\), and an empty sum represents the zero tensor.
\end{enumerate}
For algebraic \(f\) satisfying these conditions, the normal-form coordinates and coefficients can be chosen real algebraic.
\end{theorem}
\begin{proof}
Define \(x*y=A(x)y\) and \(L_x=A(x)\). We first prove \((iii)\Rightarrow(i)\). By \eqref{eq:central-squares}, the symmetric matrices \(L_x^2\) commute. Simultaneously diagonalize their finite-dimensional span. Since \([L_x^2,L_y]=0\), every \(L_y\) preserves each joint eigenspace, giving orthogonal signature blocks by \cref{sec:tensors}. On each block \(W\), restrict \(x,y\) to \(W\) and write \(L_x\) for \(L_x|_W\). Then \(L_x^2=Q(x)I_W\), where \(Q(x)=\tr(L_x^2)/\dim W\) is a nonnegative quadratic form because \(L_x\) depends linearly on \(x\). Polarizing with \(b(x,y):=\tfrac12(Q(x+y)-Q(x)-Q(y))\) gives \(L_xL_y+L_yL_x=2b(x,y)I_W\).

We show that each nonzero block \(W\) has dimension at most two; zero restrictions give unused coordinates in \eqref{eq:normal}. On a nonzero block, the odd cubic \(p_f\) attains a positive maximum \(c\) at a unit vector \(e\). The Lagrange multiplier equation is \(3(e*e)=\lambda e\); pairing with \(e\) gives \(\lambda=3c\), so \(e*e=ce\). Hence \(Q(e)=c^2\) and every eigenvalue of \(L_e\) is \(c\) or \(-c\). For unit \(v\perp e\), maximality gives
\[
\left.\frac{d^2}{dt^2}p_f(\cos t\,e+\sin t\,v)\right|_{t=0}
=6\ip{L_ev}{v}-3c\le0.
\]
A \(c\)-eigenvector perpendicular to \(e\) would give \(3c>0\), so the \(c\)-eigenspace is \(\R e\) and \(L_e=-cI\) on \(U=e^\perp\cap W\).

For \(x\in U\), the polarized identity gives \(2b(e,x)e=(L_eL_x+L_xL_e)e=c^2x-c^2x=0\), so \(b(e,x)=0\). Thus \(L_x\) anticommutes with \(L_e\) and sends its \(-c\)-eigenspace \(U\) into \(\R e\). For \(x,y\in U\), symmetry now gives \(x*y=\ip{x*y}{e}e=\ip{y}{x*e}e=-c\ip{x}{y}e\). Consequently \(L_x^2e=c^2\norm{x}^2e\) and \(L_x^2y=c^2\ip{x}{y}x\). If nonzero orthogonal \(x,y\in U\) existed, the scalar operator \(L_x^2\) would be nonzero on \(e\) and zero on \(y\). Hence \(\dim U\le1\). We obtain either a line block or an orthonormal pair \(e,u\) with \(e*e=ce\), \(e*u=-cu\), and \(u*u=-ce\), giving \(c(x^3-3xy^2)\).

For \((i)\Rightarrow(ii)\), a harmonic block has \(L_{(a,b)}=d\begin{psmallmatrix}a&-b\\-b&-a\end{psmallmatrix}\). Encoding vectors of this real plane by complex numbers,
\(L_z(w)=d\bar z\bar w\), whence
\(L_xL_yL_z(w)=d^3\bar x\,y\,\bar z\,\bar w
=L_zL_yL_x(w)\).
Line and zero blocks also satisfy \eqref{eq:half}, proving \((ii)\).

For \((ii)\Rightarrow(iii)\), extend \eqref{eq:half} by multilinearity to all slice vectors \(x,y,z\), then set \(z=y\) to obtain \eqref{eq:central-squares}.

For \((i)\Rightarrow(iv)\), take orthonormal real \(p,q\). The vectors \(v_\pm=(p\pm iq)/\sqrt2\) are Hermitian orthonormal. The harmonic tensor with cubic \(d(y^3-3yz^2)\) in these coordinates is \(\sqrt2d(v_+^{\ot3}+v_-^{\ot3})\). Orthogonal line blocks supply real unit vectors, and vectors from distinct blocks are Hermitian orthogonal. Thus the block form implies unitary decomposability.
For \((iv)\Rightarrow(i)\), we recover the vector lines from the slice space and then group their conjugation orbits into real orthogonal blocks. Suppose \(f=\sum_r\lambda_rv_r^{\ot3}\) is real and unitary decomposable. Its one-mode flattening \(x\mapsto A(x)\), extended complex linearly, sends \(x\) to \(\sum_r\lambda_r(v_r^Tx)v_rv_r^T\). The vectors \(v_r\) are independent and \(\lambda_r\ne0\), so the coefficients range over all of \(\C^m\); its image is \(\mathcal S=\spanop_\C\{v_rv_r^T\}\).
For \(U=[v_1\ \cdots\ v_m]\), the rank of \(U\diag(a_r)U^T\) equals the number of nonzero \(a_r\), since \(U\) is injective and \(U^T\) is surjective. Thus the rank-one matrices in \(\mathcal S\) lie precisely on the lines \(\C(v_rv_r^T)\), whose images recover the vector lines \(\C v_r\).

Since \(f\) is real, its flattening image \(\mathcal S\) is closed under conjugation. Conjugation preserves rank, so permutes the rank-one matrix lines in \(\mathcal S\), and hence their vector-image lines. For a line invariant under conjugation, adjust the phase to choose a real unit representative; reality then makes its coefficient real. For a pair of distinct conjugate lines, choose unit representatives \(v,\bar v\); contraction against a dual basis in all three positions proves the tensor cubes independent, forcing conjugate coefficients \(\lambda,\bar\lambda\). The identities \(v^Tv=0\) and \(v^*v=1\) make the real and imaginary parts orthogonal with norm \(1/\sqrt2\), so write \(v=(p+iq)/\sqrt2\) for real orthonormal \(p,q\). In coordinates \((a,b)\) along \(p,q\), the pair has cubic \(2^{-1/2}\Rea(\lambda(a+ib)^3)\); a plane rotation removes the phase of \(\lambda\), giving a harmonic block. Vectors and their conjugates from distinct orbits are Hermitian orthogonal, so their real and imaginary parts span orthogonal real spaces. Finally, for algebraic \(f\), use \cref{rem:decidable} to choose the block coordinates algebraically.
\end{proof}

With the signature table \(f\) as input, membership in the tractable class can be tested by checking the \(q^3\) identities in \eqref{eq:half}. Using naive \(q\times q\) matrix multiplication takes \(O(q^6)\) field operations. For rational entries or entries in a specified fixed number field, this has polynomial bit complexity in the table size.

\begin{remark}\label{rem:tensor-products}
The class is closed under orthogonal sums and tensor products on product domains, defined by \((f\ot g)((i,a),(j,b),(k,c))=f(i,j,k)g(a,b,c)\). In \eqref{eq:udeco}, tensor-product vectors \(v_r\ot w_s\) remain Hermitian orthonormal. If the two tensors are real, \cref{thm:structure} regroups the conjugation orbits of their product into lines and harmonic planes. Thus a real orthogonal holographic transformation sends the tensor product to a direct sum of domain-1 and Boolean harmonic signatures; the larger domain introduces no additional irreducible tractable blocks.
\end{remark}

\section{Omitted Proofs}\label{sec:omitted}

\subsection{Interpolation}\label{app:interpolation}

\begin{proof}[Proof of \cref{lem:spectral}]
The case \(B=0\) is immediate. We adapt the path-interpolation argument of Dyer and Greenhill \cite[Lemma~3.4]{DG00}. For a grid with \(N\ge1\) designated binary vertices, let \(Z(T)\) be its Holant value when these vertices carry \(T\). Replacing \(T\) by paths of \(k\) copies of \(B\) gives \(Z(B^k)=\sum_\mu a_\mu\mu^k\). Here \(\mu\) ranges over distinct nonzero products of \(N\) eigenvalues, and \(a_\mu\) aggregates choices with the same product. If \(B\) has \(r\) distinct nonzero eigenvalues, their multiplicities give at most \(\binom{N+r-1}{r-1}\) products. Since \(r\le q\) is fixed, the Vandermonde step recovers these aggregate weights in polynomial time. Zero eigenvalues contribute nothing for \(k\ge1\), so the same argument applies when \(B\) is singular. Replacing each nonzero eigenvalue by \(1\) or its inverse gives \(Z(P_B)=\sum_\mu a_\mu\) and \(Z(B^+)=\sum_\mu a_\mu\mu^{-1}\), respectively.
If \(B\succeq0\), only choices of the largest eigenvalue give the product \(\lambda_{\max}(B)^N\), so \(Z(P_{\lambda_{\max}(B)})=a_{\lambda_{\max}(B)^N}\). Finally, apply the first conclusion to \(MM^T\), which is available by reversal and composition and has image \(\im M\). All interpolation uses exact arithmetic in a fixed number field and has polynomial bit complexity; a fixed finite collection of these constructions is handled successively.
\end{proof}

\begin{proof}[Proof of \cref{lem:square-zero}]
We normalize the nonzero singular values of \(C\) to obtain paired shears, then compose them to obtain \(D(t)\). The relation \(C^2=0\) gives \(\im C\subseteq\ker C=(\im C^T)^\perp\).
Put \(m=\rank C\). Choose a thin singular-value decomposition \(C=L_0\Sigma R_0^T\) with real algebraic entries, where \(L_0,R_0\) are \(\dim U\times m\) matrices, \(L_0^TL_0=R_0^TR_0=I_m\), \(L_0^TR_0=0\), and \(\Sigma=\diag(\sigma_1,\ldots,\sigma_m)>0\). The column spaces of \(L_0,R_0\) are \(L,R\), respectively.

By \cref{lem:shear-parameters}, both shear families \(I_U+sC\) and \(I_U+sC^T\) are uniformly available from the fixed binary signatures \(I_U+C\) and \(I_U+C^T\).
To cube the singular values, use the following product for \(t\ne0\):
\begin{align}
&(I_U+t^{-1}C)(I_U+st^2C^T)(I_U-t^{-1}C)\notag\\
&\hspace{1em}=I_U+st^2C^T+st(CC^T-C^TC)-sCC^TC.\label{eq:cubic-shear}
\end{align}
The factors require \(t\ne0\), but their product extends polynomially to \(t=0\). By \cref{lem:coefficient}, interpolation at nonzero \(t\) makes the value \(I_U-sCC^TC\) at zero available. Changing the sign of \(s\) gives \(I_U+sCC^TC\), where \(CC^TC=L_0\Sigma^3R_0^T\).
Repeating the construction in \eqref{eq:cubic-shear} a fixed number of times yields \(C_j=L_0\Sigma^{3^j}R_0^T\), with \(I_U+sC_j\) uniformly available.
To replace every nonzero singular value by \(1\), we combine these matrices. Since \(C_iC_j=0\), path multiplication implements \(\prod_{j=0}^{d-1}(I_U+sa_jC_j)=I_U+s\sum_{j=0}^{d-1}a_jC_j\). Here \(d\) is the number of distinct positive singular values
\(\tau_1<\cdots<\tau_d\). The matrix
\((\tau_i^{3^j})_{1\le i\le d,\ 0\le j<d}\) is nonsingular.
Indeed, for real exponents \(r_0<\cdots<r_{d-1}\), a nonzero function \(\sum_{j=0}^{d-1}a_jt^{r_j}\) has at most \(d-1\) distinct zeros on \(t>0\): divide by \(t^{r_0}\) and apply Rolle's theorem inductively after differentiating.
Choose fixed real algebraic \(a_j\) solving
\(\sum_j a_j\tau_i^{3^j}=1\).
Each diagonal entry of \(\Sigma\) is one of the \(\tau_i\), so \(\sum_j a_j\Sigma^{3^j}=I_m\). The resulting square-zero matrix is \(N:=\sum_j a_jC_j=L_0R_0^T\).
Taking \(s=1\) and reversing gives \(I_U+N\) and \(I_U+N^T\); \cref{lem:shear-parameters} makes both shear families uniformly available.

Relative to \(U=L\oplus R\oplus Z\), using the columns of \(L_0,R_0\) as orthonormal bases of \(L,R\), respectively, we have
\[
N=\begin{pmatrix}0&I_m&0\\0&0&0\\0&0&0\end{pmatrix},
\qquad
N^T=\begin{pmatrix}0&0&0\\I_m&0&0\\0&0&0\end{pmatrix}.
\]
On each paired singular-vector plane the following product performs the same two-dimensional operation, while fixing \(Z\). For \(t\ne0\), path composition gives
\[
W(t)=(I_U+tN)(I_U-t^{-1}N^T)(I_U+tN)
=\begin{pmatrix}0&tI_m&0\\-t^{-1}I_m&0&0\\0&0&I_Z\end{pmatrix}.
\]
Since \(N^2=(N^T)^2=0\), the inverses on \(U\) satisfy \((I_U+N)^{-1}=I_U-N\) and \((I_U-N^T)^{-1}=I_U+N^T\).
Hence \(W(1)^{-1}=(I_U-N)(I_U+N^T)(I_U-N)\) is available by path composition, as each factor belongs to one of the available families \(I_U+sN\) and \(I_U+sN^T\).
Finally, composing \(W(t)\) with this fixed signature gives \(W(t)W(1)^{-1}=tI_L\oplus t^{-1}I_R\oplus I_Z=D(t)\), as required in \eqref{eq:torus}.

The recursion depth and number of independent parameters at each interpolation stage depend only on \(C\), so nested interpolation has polynomial cost.
\end{proof}

\subsection{Singular Slices}\label{app:singular}

Recall that \(f\) is concise if \(A(u)=0\) implies \(u=0\). This does not imply the existence of an invertible slice. For example, on five domain elements, set
\(f(1,4,4)=f(2,4,5)=f(3,5,5)=1\),
extend by argument symmetry, and set all other entries to zero. For
\(X=\spanop(e_1,e_2,e_3)\), \(Y=\spanop(e_4,e_5)\), every slice is
\[
A(u)=\begin{pmatrix}0_{3\times3}&M(u)\\M(u)^T&N(u)\end{pmatrix},
\qquad M(u)\in\R^{3\times2}.
\]
For any nonzero \(a\in\ker M(u)^T\), the vector \((a,0)\) lies in \(\ker A(u)\), so every slice is singular. Here \(A(u)_{44}=u_1\), \(A(u)_{45}=u_2\), \(A(u)_{55}=u_3\), \(A(u)_{14}=u_4\), and \(A(u)_{35}=u_5\), so \(A(u)=0\) implies \(u=0\) and \(f\) is concise.

\begin{proof}[Proof of \cref{thm:xyy}]
By \cref{rem:decidable}, choose such a decomposition, with the same dimensions, having real algebraic orthonormal bases. Apply the orthogonal holographic transformation whose matrix \(Q\) has these basis vectors as columns. We continue to write \(f\) for the transformed signature. The spaces \(X,Y\) now correspond to disjoint subdomains. We seek a largest-eigenvalue space whose projector is available by \cref{lem:spectral} and preserves a nonzero signature value. A sphere maximum will select both the spectral value and the surviving inputs.
Define the symmetric bilinear map \(B:Y\times Y\to X\) by
\(B(y,z)=f(\,\cdot\,,y,z)\), and put
\(c=\max_{\norm{y}=1}\norm{B(y,y)}\). The polarization identity \(2B(u,v)=B(u+v,u+v)-B(u,u)-B(v,v)\) shows that \(B\ne0\) implies \(c>0\).
By compactness of the unit sphere and \cref{rem:decidable}, choose a real algebraic maximizing unit vector \(y\) and write \(B(y,y)=cx\) with \(\norm{x}=1\).

For unit \(a,b\in Y\), we claim that \(\norm{B(a,b)}\le c\).
For a unit \(v\in X\), define \(Q_v\) in the chosen orthonormal basis of \(Y\) by \(a^TQ_vb=\ip{v}{B(a,b)}\) for all \(a,b\in Y\).
The symmetry of \(B\) makes \(Q_v\) real symmetric.
For every unit \(z\in Y\), \(|z^TQ_vz|=|\ip{v}{B(z,z)}|\le\norm{B(z,z)}\le c\).
The spectral theorem gives \(\norm{Q_v}_{\mathrm{op}}\le c\), and hence \(|\ip{v}{B(a,b)}|=|a^TQ_vb|\le c\). Maximizing over unit \(v\) gives \(\norm{B(a,b)}\le c\).
For \(B_y:Y\to X\), \(B_y(z)=B(y,z)\), it follows that \(\norm{B_y}_{\mathrm{op}}\le c\). Since \(B_y(y)=cx\) with \(x,y\) unit, the norm equals \(c\) and is attained at \(y\).

Let \(E=\ker(B_y^TB_y-c^2I_Y)\) be the right singular subspace of \(B_y\) for singular value \(c\), and let \(J_0=B_y|_E/c:E\to X\), an isometry. In particular \(y\in E\) and \(J_0y=x\).
The real slice is \(A(y)=\begin{psmallmatrix}0&B_y\\B_y^T&0\end{psmallmatrix}\), so \(A(y)^2=\diag(B_yB_y^T,B_y^TB_y)\). Its \(c^2\)-eigenspace is \(J_0(E)\oplus E\); by \cref{lem:spectral}, the projector onto this largest-eigenvalue space is available. Attach it to all three inputs of \(f\) to obtain a signature supported on \(J_0(E)\oplus E\), where \(J_0(E)\perp E\).
If \(\dim E=1\), an orthogonal holographic transformation identifies this support with the Boolean domain, giving \(c\ExactOne\), with \(x,y\) labeled \(1,0\). Here \(\ExactOne(i,j,k)=1\) precisely when \(i+j+k=1\) for \(i,j,k\in\{0,1\}\).
On a cubic graph this signature counts perfect matchings, up to \(c\) per vertex. Counting perfect matchings in cubic bipartite graphs is \(\shP\)-complete \cite[Theorem~6.2(1)]{DL92}, so the available signature proves hardness.

Suppose \(\dim E\ge2\). The maximality condition will give a four-dimensional restriction with an explicit perfect-matching interpretation. For any unit \(z\in E\cap y^\perp\), put \(x_z=J_0z\) and \(u(t)=\cos t\,y+\sin t\,z\). Since \(B(y,z)=cx_z\) and \(x_z\perp x\), expansion gives
\[
\norm{B(u(t),u(t))}^2
=c^2+\bigl(2c^2+2c\ip{x}{B(z,z)}\bigr)t^2+O(t^3).
\]
Maximality makes the quadratic coefficient nonpositive, so \(\ip{x}{B(z,z)}\le-c\). Together with \(\norm{B(z,z)}\le c\), this gives \(B(z,z)=-cx\). Homogeneity and polarization yield \(B(z,w)=-c\ip{z}{w}x\) for all \(z,w\in E\cap y^\perp\). Fix one such real algebraic unit \(z\).

Let \(P\) be the available projector onto \(J_0(E)\oplus E\).
The block of \(P A(z)P\) from \(E\) to \(J_0(E)\) maps
\(y\longmapsto cx_z\), \(z\longmapsto-cx\), and \(E\cap\spanop(y,z)^\perp\longmapsto0\),
by this polarization identity. Thus \((PA(z)P)^2=c^2P_4\), where \(P_4\) projects onto the orthonormal four-space
\(\spanop(x,x_z,y,z)\).
The projector \(P_4\) is available by \cref{lem:spectral}. Attach it to all inputs and apply an orthogonal holographic transformation with the displayed orthonormal vectors as coordinate axes. On this domain of size four, the only nonzero unordered entries are \(f(x,y,y)=c\), \(f(x,z,z)=-c\), and \(f(x_z,y,z)=c\).

In coordinates \(\xi=(a,b,u,v)^T\) along \((x,x_z,y,z)\), the cubic is
\[
p_f(\xi)=\frac{3c}{2}\bigl[(a-ib)(u+iv)^2+(a+ib)(u-iv)^2\bigr].
\]
On this four-space, put
\[
H=[\,x-ix_z\quad y+iz\quad x+ix_z\quad y-iz\,].
\]
Since \(H^T\xi=(a-ib,u+iv,a+ib,u-iv)^T\), the holographic transformation \(H^{-1}\) substitutes \(H^{-T}\xi\) in \(p_f\), giving \((c/2)(\ExactOne\oplus\ExactOne)\), with each Boolean block ordered as \((1,0)\). The edge signature becomes \(H^TH=2\begin{psmallmatrix}0&I_2\\I_2&0\end{psmallmatrix}\).
Each vertex chooses one of the two blocks, and each edge forces opposite block choices at its endpoints. Within each block, label \(1\) denotes a matching edge and label \(0\) a nonmatching edge; the edge signature preserves this status. On a cubic bipartite graph with \(n\) vertices, \(m\) edges, and \(k\) connected components, valid assignments therefore correspond to perfect matchings and two block choices per component. The value is \(2^m(c/2)^n2^k\) times its number of perfect matchings, with factors from edges, vertices, and component choices, respectively. Thus the same perfect-matching hardness applies.
\end{proof}

\begin{proof}[Proof of \cref{thm:singular}]
We use a maximum-rank slice to obtain a nonzero square-zero matrix, whose scalings extract a signature of the form in \cref{thm:xyy}. Choose a real algebraic \(e\) such that \(B=A(e)\) has maximum rank \(r\), by \cref{rem:decidable}.
Put \(U=\im B\), \(K=\ker B\); then \(V=U\oplus K\), \(U\perp K\), and \(0<r<\dim V\). Choose real algebraic orthonormal bases of \(U\) and \(K\). Apply the orthogonal holographic transformation with these basis vectors as columns of \(Q\), keeping the same notation for the transformed signature, slices, and unary vectors.
Relative to \(U\oplus K\), write
\[
A(y)=\begin{pmatrix}D_y&E_y\\E_y^T&H_y\end{pmatrix},
\qquad B=\begin{pmatrix}B_U&0\\0&0\end{pmatrix}.
\]
The restriction \(B_U:U\to U\) is invertible, since \(U\cap\ker B=\{0\}\).
For every \(y\in V\), the matrix \(B+tA(y)=A(e+ty)\) has rank at most \(r\) by the choice of \(e\).
For \(t\) near zero, put \(P_t=B_U+tD_y\), which is invertible. Block Gaussian elimination with \(L_t=\begin{psmallmatrix}I&0\\-tE_y^TP_t^{-1}&I\end{psmallmatrix}\) gives
\[
L_t(B+tA(y))L_t^T=\diag\bigl(P_t,\,tH_y-t^2E_y^TP_t^{-1}E_y\bigr).
\]
The second block, called the \emph{Schur complement}, must vanish: both elimination matrices are invertible and \(P_t\) already has rank \(r\). The resulting rational identity holds near zero. Expanding \(P_t^{-1}=B_U^{-1}-tB_U^{-1}D_yB_U^{-1}+O(t^2)\) and comparing the coefficients of \(t,t^2,t^3\) in the vanishing Schur complement gives
\begin{equation}\label{eq:schur}
H_y=0,\qquad E_y^TB_U^{-1}E_y=0,\qquad
E_y^TB_U^{-1}D_yB_U^{-1}E_y=0.
\end{equation}
For subspaces \(U_1,U_2,U_3\), write \(f(U_1,U_2,U_3)=0\) when \(f(u_1,u_2,u_3)=0\) for all \(u_i\in U_i\). The first identity says that \(f(K,K,V)=0\). By symmetry, for \(k\in K\), the slice \(A(k)\) vanishes whenever either input lies in \(K\), so it is supported on \(U\).
Denote its \(U,U\) block by \(Q_k\), and set \(C_k=B_U^{-1}Q_k\).

For \(y\in U\), symmetry gives \(A(y)k=A(k)y\), whose \(U\)-coordinates are \(E_yk=Q_ky\).
Multiplying the second identity of \eqref{eq:schur} by \(k^T\) and \(k\) gives \(0=k^TE_y^TB_U^{-1}E_yk=y^TQ_kB_U^{-1}Q_ky\) for every \(y\in U\).
Since \(Q_kB_U^{-1}Q_k\) is symmetric, it is zero, and hence \(C_k^2=0\).
Replacing \(k\) by \(k+l\) and subtracting the two square-zero identities gives \(C_kC_l+C_lC_k=0\).
Multiplying the third identity of \eqref{eq:schur} by \(k^T\) and \(k\) gives \((C_ky)^TD_y(C_ky)=0\), which is \(f(y,C_ky,C_ky)=0\).
Thus, for all \(k,l\in K\),
\begin{equation}\label{eq:nilpotent-identities}
C_k^2=0,\qquad C_kC_l+C_lC_k=0,\qquad
f(y,C_ky,C_ky)=0\quad(y\in U).
\end{equation}
The square-zero identity supplies scalings, anticommutation will control invariant subspaces, and the last identity eliminates high-weight components. Some \(Q_k\ne0\); otherwise \(A(k)=0\) for every \(k\in K\), contradicting conciseness. Choose such a real algebraic \(k\in K\) and put \(C=C_k\).

The image projector \(P_U\) and pseudoinverse \(B^+\), equal to \(B_U^{-1}\) on \(U\) and zero on \(K\), are available by \cref{lem:spectral}.
Attach \(P_U\) to all inputs to obtain the available signature \(f_U=P_U^{\ot3}f\).
The fixed path \(B^+A(e+k)\) has \(U,U\) block \(B_U^{-1}(B_U+Q_k)=I_U+C\) and vanishes on \(K\); its reversal gives \(I_U+C^T\) on \(U\).
Let \(L=\im C\), \(R=\im C^T\), and \(Z=U\cap(L\oplus R)^\perp\).
By \cref{lem:square-zero}, these subspaces are pairwise orthogonal and the family \(D(t)\) in \eqref{eq:torus} is uniformly available.
Choose paired orthonormal singular-vector bases \(l_1,\ldots,l_m\) of \(L\) and \(r_1,\ldots,r_m\) of \(R\), where \(m=\rank C\ge1\), and complete them with an orthonormal basis of \(Z\).
Apply the corresponding orthogonal holographic transformation on \(U\), extended by the identity on \(K\). We use these coordinates for \(f\) and \(f_U\); operators on \(U\) are extended by zero on \(K\). Thus
\[
U=L\oplus R\oplus Z,\qquad
C=\begin{pmatrix}0&\Sigma&0\\0&0&0\\0&0&0\end{pmatrix},
\qquad \Sigma=\diag(\sigma_1,\ldots,\sigma_m)>0.
\]
In particular \(Cr_i=\sigma_i l_i\). Attaching \(D(t)\) to each input of \(f_U\) gives the uniformly available family \(D(t)^{\ot3}f_U\).

For \(z\in\ker(C|_U)=L\oplus Z\), substitute \(y+tz\) for \(y\) in the last identity of \eqref{eq:nilpotent-identities}.
Since \(C(y+tz)=Cy\), its linear coefficient gives \(f(z,Cy,Cy)=0\). As \(Cy\) ranges over \(L\), polarization yields \(f(L,L,L\oplus Z)=0\).
For any ternary signature on \(U\), a subscript such as \(LLR\) denotes its component with two \(L\) inputs and one \(R\) input, in any order, and zero elsewhere; for \(f\), these subscripts refer to \(f_U\).
Under \(D(t)^{\ot3}\), each \(L,R,Z\) input contributes a factor \(t,t^{-1},1\), respectively; equivalently, assign them weights \(1,-1,0\).
The only components with weight greater than one are \(f_{LLL}\) of weight \(3\) and \(f_{LLZ}\) of weight \(2\); both vanish.
Thus the highest exponent is at most one, and its coefficient at \(t^1\) is \(G_+=f_{LLR}+f_{LZZ}\).

If \(G_+\ne0\), \cref{lem:coefficient} makes this signature available. If \(f_{LZZ}=0\), delete the unused domain elements and regard \(G_+\) as a signature on \(L\oplus R\). Then \cref{thm:xyy}, with \(X=R\) and \(Y=L\), proves \(\Holantstar(G_+)\) is \(\shP\)-hard.
Otherwise we seek a projector that kills \(R\) and preserves a nonzero \(LZZ\) value. Put \(q(z)=f_{LZZ}(\,\cdot\,,z,z)\in L\). By symmetry and polarization, \(q\) is not identically zero, so its norm attains a positive maximum on the unit sphere of \(Z\).
By \cref{rem:decidable}, choose a real algebraic maximizing unit vector \(z\) and write \(q(z)=cx\), where \(c>0\) and \(\norm{x}=1\).
Define \(M_z:Z\to L\) by \(M_zw=f_{LZZ}(\,\cdot\,,z,w)\), so \(M_zz=cx\). We also need \(M_z^Tx=cz\): together these identities place both inputs in the image of the slice used for projection.
The directional derivative is \(Dq(z)[w]:=\left.\frac{d}{dt}q(z+tw)\right|_{t=0}=2M_zw\). Hence the gradient of \(\norm{q(z)}^2\) is \(4M_z^Tq(z)\); at the chosen maximum it equals \(\lambda z\).
Taking its inner product with \(z\) gives \(\lambda=4\norm{q(z)}^2=4c^2\), and hence \(M_z^Tx=cz\).

Let \(S\) be the slice of \(G_+\) at \(z\). On \(L\oplus Z\) it has matrix \(\begin{psmallmatrix}0&M_z\\M_z^T&0\end{psmallmatrix}\), and it vanishes on \(R\).
Thus \(Sz=cx\) and \(Sx=cz\), so both \(x,z\) lie in \(\im S\).
Moreover, \(\im S=\im M_z\oplus\im M_z^T\), with the two summands contained in \(L,Z\), respectively.
The image projector \(P\) is available by \cref{lem:spectral}; it kills \(R\), preserves \(L,Z\), and fixes \(x,z\).
Attaching \(P\) to all three inputs of \(G_+\) therefore removes its \(LLR\) component and retains value \(c\) at \((x,z,z)\).
Deleting the unused domain elements gives a nonzero signature on \(L\oplus Z\), supported only on permutations of \(L\ot Z\ot Z\). Its Holant problem is \(\shP\)-hard by \cref{thm:xyy}, with \(X=L\) and \(Y=Z\).

If \(G_+=0\), we first identify the invertible coupling between \(L\) and \(R\), then use a transpose shear to produce an \(RRZ\) component. A trace identity will prove that this component is nonzero.
The components \(f_{LLR}\) and \(f_{LZZ}\) have disjoint supports, so each vanishes.
Together with \(f(L,L,L\oplus Z)=0\), this gives \(f_U(L,L,U)=0\) and \(f_U(L,Z,Z)=0\).
Block multiplication gives
\[
Q_k=B_UC=\begin{pmatrix}
0&(B_U)_{L,L}\Sigma&0\\
0&(B_U)_{R,L}\Sigma&0\\
0&(B_U)_{Z,L}\Sigma&0
\end{pmatrix}.
\]
Since \(Q_k\) is symmetric, \((B_U)_{L,L}\Sigma=(B_U)_{Z,L}\Sigma=0\), and \((B_U)_{R,L}\Sigma\) is symmetric.
As \(\Sigma\) is invertible and \(B_U\) is symmetric, we obtain
\begin{equation}\label{eq:B-block}
B_U=\begin{pmatrix}
0&F&0\\ F^T&D&D_{RZ}\\0&D_{RZ}^T&E
\end{pmatrix},
\qquad S_0=\Sigma F=F^T\Sigma.
\end{equation}
Here \(F\) is invertible: \(B_U\) maps \(L\) injectively into \(R\), and these spaces have equal dimension. Hence \(S_0\) is also invertible.
The only nonzero block of \(Q_k\) is its \(R,R\) block, equal to \(F^T\Sigma=S_0\).

Write \(e=e_L+e_R+e_Z+e_K\) for its orthogonal components.
Since \(A(k)e=A(e)k=Bk=0\), invertibility of the \(R,R\) block of \(Q_k\) gives \(e_R=0\).
For every \(l\in K\) and \(v\in U\), anticommutation in \eqref{eq:nilpotent-identities} gives \(C_l(Cv)=-C(C_lv)\in L\), so \(C_l\) preserves \(L=\im C\).
We can therefore define \(N=C_{e_K}|_L\), and \(C_{e_K}^2=0\) implies \(N^2=0\).
The first block column of \(C_{e_K}\) has blocks \(N,0,0\), so the first block row of \(C_{e_K}^T\) is \((N^T,0,0)\). Multiplying it by the \(R\) block column of \(B_U\) in \(Q_{e_K}=C_{e_K}^TB_U\) gives \((Q_{e_K})_{L,R}=N^TF\).
For \(z\in Z\), define the \(m\times m\) matrix \(F_z\) by \((F_z)_{ij}=f(l_i,r_j,z)\).
Now evaluate the \(L,R\) block \(F\) of \(B=A(e)\). The contribution of \(e_L\) vanishes by \(f_U(L,L,U)=0\), and \(e_R=0\). The contributions of \(e_Z\) and \(e_K\) are \(F_{e_Z}\) and \(N^TF\), respectively.
Thus \(F=F_{e_Z}+N^TF\), or equivalently \(F_{e_Z}=F-N^TF\).

We now turn this coupling into a candidate hard signature. The only components of \(f_U\) containing an \(L\) input are \(f_{LRR}\) and \(f_{LRZ}\).
The uniformly available transpose shear \(I_U+sC^T\) sends the coefficient vector \(l_i\) to \(l_i+s\sigma_i r_i\), fixing \(R\oplus Z\).
Every nonzero component of \(f_U\) has at most one \(L\) input, so attaching the shear to all three inputs gives a polynomial of degree at most one in \(s\): \((I_U+sC^T)^{\ot3}f_U=f_U+sH\).
Replacing the \(L\) input in \(LRR\) or \(LRZ\) produces \(RRR\) or \(RRZ\), respectively. Thus \(H\) has only these two component types, and is available by \cref{lem:coefficient}.
For \(z\in Z\), let \((K_z)_{ij}=H(r_i,r_j,z)\).
Replacing the \(L\) input in either of the first two positions gives \((K_z)_{ij}=\sigma_i(F_z)_{ij}+\sigma_j(F_z)_{ji}\), hence \(K_z=\Sigma F_z+F_z^T\Sigma\).

It remains to prove that the \(RRZ\) component survives. After multiplication by \(S_0^{-1}\), its main term has nonzero trace and the square-zero corrections have trace zero. Substitute \(F_{e_Z}=F-N^TF\), and set \(N'=\Sigma^{-1}N\Sigma\). Using \(S_0=\Sigma F=F^T\Sigma\), we obtain
\[
K_{e_Z}=2S_0-\Sigma N^TF-F^TN\Sigma
       =2S_0-N'^TS_0-S_0N'.
\]
Since \(N'\) is similar to \(N\), it is square-zero and \(\tr N'=0\). If \(K_{e_Z}=0\), cyclicity of trace gives
\[
0=\tr(S_0^{-1}K_{e_Z})=2m-2\tr N'=2m,
\]
contrary to \(m\ge1\). Therefore \(H_{RRZ}\ne0\).

Finally \(D(t)^{\ot3}H=t^{-3}H_{RRR}+t^{-2}H_{RRZ}\).
Since \(-2>-3\), \cref{lem:coefficient} makes \(H_{RRZ}\) available.
Delete the unused domain elements and regard \(H_{RRZ}\) as a signature on \(R\oplus Z\). This nonzero signature has one \(Z\) input and two \(R\) inputs, so \cref{thm:xyy}, with \(X=Z\) and \(Y=R\), proves hardness. Both \(H\) and the scaling family \(D(t)\) are available from \(f\), so \(\Holantstar(H_{RRZ})\le_T\Holantstar(f)\).

The parameter families are uniformly available by \cref{lem:shear-parameters,lem:square-zero}. The number of interpolation stages depends only on \(f\), so the reduction is polynomial-time.
\end{proof}

\subsection{Regular Slices}\label{app:regular}

\begin{proof}[Proof of \cref{lem:binary}]
Choose \(v\) with \(c=p(v)\ne0\), and let \(T\) be the symmetric trilinear form of \(p\).
If every restriction \(p(sv+tw)\) were cubical, its \(s^3\) and \(s^2t\) coefficients would force it to equal \(c(s+T(v,v,w)t/c)^3\). Comparing \(t^3\) coefficients gives \(p(w)=T(v,v,w)^3/c^2\) for every \(w\), making \(p\) a global cube, a contradiction.
Choose the plane and its orthonormal basis algebraically by \cref{rem:decidable}.

A noncubical binary cubic factors over \(\C\) as a nonzero multiple of \(\ell_1^2\ell_2\) or \(\ell_1\ell_2\ell_3\), with pairwise nonproportional \(\ell_i\).
In the first case, take \(x=\ell_1,y=\ell_2\). In the second, write \(\ell_3=a\ell_1+b\ell_2\), where \(ab\ne0\), and take \(x=a\ell_1,y=b\ell_2\), giving a multiple of \(xy(x+y)\).
The factors and substitutions have algebraic coefficients, and a common algebraic cube-root scaling absorbs the remaining scalar.
\end{proof}

\begin{proof}[Proof of \cref{lem:complex-hard}]
For \(n\ge2\), we use available complex-linear input substitutions and restriction to two complex coordinates to obtain a hard domain-4 signature.
Let \(H_u=T(u,\,\cdot\,,\,\cdot\,)\) be the complex symmetric slices. Since \(f(u,v,w)=\Rea(v^TH_uw)\) and the Euclidean inner product is \(\Rea(v^*w)\), the real slice acts as \(A(u)v=\overline{H_u}\,\bar v\). Invertibility of \(B=A(e)\) gives \(B^{-1}v=H_e^{-1}\bar v\), so \(A(u)B^{-1}v=\overline{H_uH_e^{-1}}v\).
Each slice is conjugate-linear in its input; composing two such maps cancels the conjugation. Thus the available path \(A(u)B^{-1}\) is \(\rho(\overline{R_u})\) for \(R_u=H_uH_e^{-1}\); reversal gives coefficient action \(R_u^*\).
Let \(\varepsilon_1,\ldots,\varepsilon_n\) be the standard complex basis. Every fixed finite collection from the coefficient families \(I+\sum_{i=1}^n t_iR_{\varepsilon_i}\) and \(I+\sum_{i=1}^n s_iR_{\varepsilon_i}^*\), at algebraic parameters, represents available real binary signatures: use the path at unary \(e+\sum_i t_i\varepsilon_i\), or its reversal at \(e+\sum_i\bar s_i\varepsilon_i\), respectively. Each complex vector specifies a real unary through its real and imaginary coordinates.

Let \(K\le\GL_n(\C)\) be the smallest closed subgroup containing the invertible values of these coefficient families. It is connected by \cref{lem:words}.
If a nonzero proper subspace \(F\) were \(K\)-invariant, subtracting the identity from invertible \(I+tR_u\) and \(I+tR_u^*\) would make \(F\) invariant under all \(R_u,R_u^*\). Their adjoint closure makes \(F^\perp\) invariant too. Conjugating shows that \(\bar F\) and its orthogonal complement are invariant under \(\bar R_u\) and their adjoints. Thus \(\iota(\bar F)\) and its real orthogonal complement would be invariant under \(A(u)B^{-1}=C_u^T\) and its transposes, contradicting \cref{lem:commutant}. Hence \(K\) acts irreducibly on \(\C^n\).

To obtain the identities \(L_ye'=y\) and \(L_yz=L_zy\) required by \cref{thm:pencil}, reindex by \(e'=H_ee\) and \(L_y=R_{H_e^{-1}y}\). Writing \(u=H_e^{-1}y\), symmetry gives
\[
\begin{aligned}
L_{e'}&=R_e=I,\\
L_ye'&=H_ue=H_eu=y,\\
L_yz&=H_{H_e^{-1}y}H_e^{-1}z=H_{H_e^{-1}z}H_e^{-1}y=L_zy.
\end{aligned}
\]
Thus \cref{thm:pencil} on \(\C^n\) yields \(K=\GL_n(\C)\).
By \cref{lem:words}, every fixed invertible algebraic complex coefficient matrix \(R\) is a finite product of the displayed families at algebraic parameters. Under \(R\mapsto\rho(\bar R)\), each factor is an available real binary signature, and serial composition gives \(\rho(\bar R)\).

These available matrices implement complex-linear substitutions, so we restrict to a two-dimensional complex subspace, represented by four real domain elements. For a nonzero algebraic Hermitian orthogonal projector \(P\), the matrix \(\rho(I+P)=I+\rho(P)\) is available and positive definite: it acts by \(2\) on \(\im\rho(P)\) and by \(1\) on \(\ker\rho(P)\). Its largest-eigenvalue projector is therefore \(\rho(P)\), available by \cref{lem:spectral}.

For \(n\ge2\), a cubical \(p\) would make every complex slice have rank at most one, contradicting invertibility of \(H_e\).
By \cref{lem:binary}, choose a complex two-dimensional subspace with an algebraic Hermitian orthonormal basis and noncubical restriction, and let \(P\) be its Hermitian orthogonal projector. Attach \(\rho(P)\) to all inputs. A unitary coordinate change makes \(P=\diag(I_2,0)\) in complex coordinates, giving an orthogonal holographic transformation to a real-valued domain-4 signature.
The algebraic input substitution \(S\) in \cref{lem:binary} is realized by the available binary signature \(\rho(S^*\oplus I_{n-2})\).
The resulting real signature has cubic \(\Rea(z^2w)\) or \(\Rea(zw(z+w))\).
In the latter case, \(\Rea((tz)^2w+(tz)w^2)=t^2\Rea(z^2w)+t\Rea(zw^2)\) for real \(t\). Powers of a fixed binary signature scaling \(z\) by a rational \(\eta>1\) supply \(t=\eta^k\); the coefficient extraction of \cref{lem:real-hard} therefore gives \(\Rea(z^2w)\).
Write \(z=a+ib\), \(w=c+id\), so \(\Rea(z^2w)=(a^2-b^2)c-2abd\). Let \(h\) be the resulting symmetric domain-4 signature; then \(\Holantstar(h)\le_T\Holantstar(f)\). After reordering the real coordinates as \((a,b,c,d)\), take \(X=\spanop(e_3,e_4)\) and \(Y=\spanop(e_1,e_2)\). The signature \(h\) is nonzero and supported only on permutations of \(X\ot Y\ot Y\), so \cref{thm:xyy} proves hardness.

For \(n=1\), \(p(z)=\alpha z^3\) with \(\alpha\ne0\). Choose algebraic \(\beta\) with \(|\beta|=1\) and \(\alpha\beta^3=|\alpha|\), and put \(d=|\alpha|\). The plane rotation \(z\mapsto\beta z\) gives an orthogonal holographic transformation to the Boolean signature \([d,0,-d,0]\), whose cubic is \(d(x^3-3xy^2)\). Its Holant problem is polynomial-time computable by \cref{prop:algorithm}.
\end{proof}

\end{document}